\documentclass[times,twocolumn,final,longtitle]{elsarticle}
\usepackage[T1]{fontenc}
\usepackage[utf8]{inputenc} 

\usepackage{medima}
\usepackage{framed,multirow}
\usepackage{threeparttable}
\usepackage{booktabs}
\usepackage{amsmath}
\usepackage{captcont}

\usepackage{amssymb}
\usepackage{latexsym}

\usepackage{url}
\usepackage{xcolor}

\usepackage{hyperref}

\definecolor{newcolor}{rgb}{.8,.349,.1}

\usepackage[switch]{lineno}

\journal{Medical Image Analysis}

\begin{document}

\verso{Bai \textit{et~al.}}

\begin{frontmatter}

\title{\textcolor{red}{Findings from the Foundation Model Challenge for Ultrasound Biometry (FoundUS)}}


\author[1]{Jieyun \snm{Bai}}

\author[2]{Jiake \snm{Li}}

\author[2]{Jingyi \snm{He}}

\author[2]{Ruiling \snm{Yan}}

\author[3,4]{Mohamed \snm{Hammad}}

\author[5]{Harshit \snm{Agrawal}}

\author[6]{Chen \snm{Ma}}

\author[6]{Yunshu \snm{Li}}

\author[6]{Ersi \snm{Wang}}

\author[6]{Ziyang \snm{Huang}}

\author[6]{Yuan \snm{Yin}}

\author[6]{Yuanyuan \snm{Wang}}

\author[6]{Yi \snm{Guo}}

\author[7]{Jonatan \snm{Ruiz-Molsgaard}}

\author[7]{Bulat \snm{Ibragimov}}

\author[8]{Yixuan \snm{Zhang}}

\author[8,9]{Qing \snm{Xu}}

\author[8,9]{Yue \snm{Li}}

\author[8]{Xiangjian \snm{He}}

\author[10]{Zhen \snm{Chen}}

\author[11]{Cheng-Wei \snm{Lin}}

\author[12]{Jiansong \snm{Zhang}}

\author[13]{Yongji \snm{Wu}}

\author[13]{Ye \snm{Yang}}

\author[12]{Shilong \snm{Yang}}

\author[12,13]{Linlin \snm{Shen}}

\author[14,15]{Ilia \snm{Semenkov}}

\author[16,17]{Yaofei \snm{Duan}}

\author[18,19]{Yuhao \snm{Huang}}

\author[19]{Rusi \snm{Chen}}

\author[16]{Sihan \snm{Huang}}

\author[18]{Hongyuan \snm{Zhang}}

\author[16]{Tao \snm{Tan}}

\author[20]{Hamza \snm{Rasaee}}

\author[21]{Hassan \snm{Rivaz}}

\author[22]{Junxiao \snm{Chen}}

\author[23]{Shilong \snm{Dong}}

\author[23]{Hongbo \snm{Zhu}}

\author[24]{Kazuyuki \snm{Inoue}}

\author[24]{Kosuke \snm{Shigematsu}}

\author[25,26,27]{Ho-min \snm{Park}}

\author[28]{Michael D. \snm{Jochum}}

\author[29]{Xuwen \snm{Qiu}}

\author[29]{Bo \snm{Du}}

\author[30]{Khurram \snm{Afroz}}

\author[31]{Monika \snm{Agrawal}}

\author[32]{Zhaoyu}

\author[33]{Qianye \snm{Yang}}

\author[34]{Yipei \snm{Wang}}

\author[35]{Manasee Dnyaneshwar \snm{Dhore}}

\author[35]{Vasanth \snm{Ambrose}}

\author[36]{Xiaoshuang \snm{Li}}

\author[37]{Yifei \snm{Chen}}

\author[36]{Feiwei \snm{Qin}}

\author[38]{Rodrigo \snm{Medellin-Robles}}

\author[38]{Flavio A. \snm{Juarez-Castro}}

\author[39]{Stacy Atieno}

\author[40]{Li \snm{Wang}}

\author[2]{Yu \snm{Zhang}}

\author[41]{Yuxin \snm{Huang}}

\author[42]{\snm{Dang} Van Anh Kiet}

\author[43]{Vien Ngoc \snm{Dang}}

\author[44]{Fangyijie \snm{Wang}}

\author[44]{Kathleen \snm{Curran}}

\author[45]{Mohammad \snm{Yaqub}}

\author[43]{Karim \snm{Lekadir}}

\author[46]{Jun \snm{Ma}}

\author[47]{Guang \snm{Yang}}

\author[48]{Jichao \snm{Zhao}}

\author[49]{Shuo \snm{Li}}


\address[1]{Department of Cardiovascular Surgery, The First Affiliated Hospital of Jinan University, Jinan University, Guangzhou, China}
\address[2]{Jinan University, Guangzhou, China}
\address[3]{EIAS Data Science Lab, College of Computer and Information Sciences, Prince Sultan University, Riyadh, Saudi Arabia}
\address[4]{Faculty of Computers and Information, Menoufia University, Shibin El Kom, Egypt}
\address[5]{AIATELLA Oy, Helsinki, Finland}
\address[6]{Fudan University, Shanghai, China}
\address[7]{Department of Computer Science, University of Copenhagen, Copenhagen, Denmark}
\address[8]{University of Nottingham Ningbo China, Ningbo, China}
\address[9]{University of Nottingham, Nottingham, United Kingdom}
\address[10]{Department of Data Science and Artificial Intelligence, The Hong Kong Polytechnic University, Hong Kong, China}
\address[11]{Alpha Intelligence Manifolds, Inc.,  Taiwan, China}
\address[12]{School of Computer Science and Software Engineering, Shenzhen University, Shenzhen, China}
\address[13]{Computer Vision Institute, School of Artificial Intelligence, Shenzhen University, Shenzhen, China}
\address[14]{AXXX, Moscow, Russia}
\address[15]{Centre for Bioelectric Interfaces, Institute for Cognitive Neuroscience, HSE University, Moscow, Russia}
\address[16]{Faculty of Applied Sciences, Macao Polytechnic University, Macau, China}
\address[17]{Netherlands Cancer Institute, Amsterdam, The Netherlands}
\address[18]{Centre for Artificial Intelligence and Robotics, Hong Kong Institute of Science \& Innovation, Chinese Academy of Sciences, Hong Kong, China}
\address[19]{Medical Ultrasound Image Computing (MUSIC) Lab, School of Biomedical Engineering, Medical School, Shenzhen University, Shenzhen, China}
\address[20]{Concordia University, Montreal, QC, Canada}
\address[21]{Department of Electrical and Computer Engineering, Concordia University, Montreal, QC, Canada}
\address[22]{Department of Information, The Third Affiliated Hospital of Naval Medical University, Shanghai, China}
\address[23]{Shenyang Ligong University, Shenyang, China}
\address[24]{Department of Information Engineering, National Institute of Technology, Oita College, Oita, Japan}
\address[25]{Jan and Dan Duncan Neurological Research Institute, Baylor College of Medicine, Houston, TX, USA}
\address[26]{Data Science Center, Texas Children's Hospital, Houston, TX, USA}
\address[27]{Department of Pediatrics, Baylor College of Medicine, Houston, TX, USA}
\address[28]{Department of Obstetrics and Gynecology, Baylor College of Medicine and Texas Children's Hospital, Houston, TX, USA}
\address[29]{School of Computer Science, Wuhan University, Wuhan, China}
\address[30]{Indian Institute of Technology Delhi, New Delhi, India}
\address[31]{Centre for Applied Research in Electronics, Indian Institute of Technology Delhi, New Delhi, India}
\address[32]{Central South University, Changsha, China}
\address[33]{University of Oxford, Oxford, United Kingdom}
\address[34]{University College London, London, United Kingdom}
\address[35]{Healthcare Technology Innovation Centre, Indian Institute of Technology Madras, Chennai, India}
\address[36]{Hangzhou Dianzi University, Hangzhou, China}
\address[37]{Tsinghua University, Beijing, China}
\address[38]{Bloom Standard, USA}
\address[39]{Aga Khan University Hospital, Nairobi, Kenya}
\address[40]{Guangzhou Medical University, Guangzhou, China}
\address[41]{Southern Medical University, Guangzhou, China}
\address[42]{Department of Diagnostic Imaging, Cho Ray Hospital, Ho Chi Minh City, Vietnam}
\address[43]{Department of Mathematics and Computer Science, University of Barcelona, Barcelona, Spain}
\address[44]{University College Dublin, Dublin, Ireland}
\address[45]{Mohamed bin Zayed University of Artificial Intelligence, Abu Dhabi, United Arab Emirates}
\address[46]{Princess Margaret Cancer Centre, University Health Network, Toronto, Canada}
\address[47]{Department of Bioengineering, Imperial College London, London, United Kingdom}
\address[48]{Auckland Bioengineering Institute, The University of Auckland, Auckland, New Zealand}
\address[49]{Case Western Reserve University, Cleveland, OH, USA}

\received{30 June 2025}
\begin{abstract}
\textcolor{red}{Ultrasound biometry converts anatomical images into quantitative values for prenatal screening, labour monitoring, and cardiac assessment. Its clinical value depends on reproducibility. Automated methods are usually developed for a single application. It remains unclear whether one model can localise landmarks and derive measurements consistently across views, structures, and acquisition settings. The Foundation Model Challenge for Ultrasound Biometry (FoundUS) was launched with MICCAI 2026 to address this question. Each submission had to use a single model. The model had to localise landmarks and derive measurements across nine tasks. These tasks covered prenatal, intrapartum, and adult cardiac ultrasound, nine standard planes, 60 landmarks, and 20 parameters. Localisation accuracy and measurement error were scored separately. The dataset contained 199,207 images from four centres and six scanners. We describe the challenge design and review the ten highest-ranked solutions from 31 teams and 3,029 submissions. We analyse their preprocessing, augmentation, learning strategy, architecture, and post-processing. Mean absolute errors were 8.7 px for cervical length, 10.6 px for femur length, 5.2 px for the angle of progression, and 5.5 px for inferior vena cava diameter. Errors were 41.9 px for head circumference and 89.9--139.1 px for abdominal circumference. In these tasks, landmark errors of 20--30 px were amplified by ellipse geometry. Rankings changed with the weighting of the two error types. Accuracy is encouraging within individual tasks. However, no single model measured consistently across planes, domains, and annotation budgets. Clinical implementation therefore requires further work. The dataset, evaluation protocol, and solutions are publicly available.}

\end{abstract}

\begin{keyword}
\KWD \textcolor{red}{Foundation model \sep Ultrasound biometry \sep Landmark localisation \sep Challenge report}
\end{keyword}

\end{frontmatter}



\section{Introduction}
\subsection{Clinical Background}
Ultrasound biometry turns anatomical images into quantitative measurements that inform clinical decisions across pregnancy, labour and cardiovascular care. In prenatal screening, measurements such as fetal head circumference, abdominal circumference and femur length are used to estimate fetal weight, assess size relative to gestational age and monitor growth across serial examinations. During labour, the angle of progression provides a quantitative assessment of fetal head descent. In echocardiography, measurements of cardiac dimensions and ventricular function help characterize disease and track changes over time. The clinical value of these measurements depends on obtaining them consistently enough to distinguish biological change from measurement variation.

Manual measurement requires operators to identify an appropriate imaging plane, recognize anatomical boundaries and place calipers or trace contours according to task-specific conventions. Repeating these steps across views and measurements takes time, and differences in landmark placement can produce variation both within and between observers. Automated approaches have been evaluated for fetal biometry and for echocardiographic quantification, and each reports encouraging performance within its own application. What such studies leave open is whether a single model can carry accurate landmark localization and measurement across imaging views, anatomical structures and acquisition settings---a question that cannot be settled from within any one application.

\subsection{Challenges}

\textcolor{red}{Every application follows the same basic operation. First, localise the landmarks that define a measurement. Second, convert their configuration into a quantitative value. Extending this operation to prenatal, intrapartum, and cardiac examinations introduces heterogeneity in imaging planes, landmark definitions, and measurement geometry.} Errors in landmark placement propagate into derived biometric parameters, but how far they propagate depends on the spatial relationships and geometric rules underlying each measurement. Reliable unified biometry therefore demands more than accurate point localization: it has to preserve task-specific anatomical meaning while learning from heterogeneous and unevenly annotated data. The principal challenges are as follows.

\begin{figure*}[t]
	\centering
\includegraphics{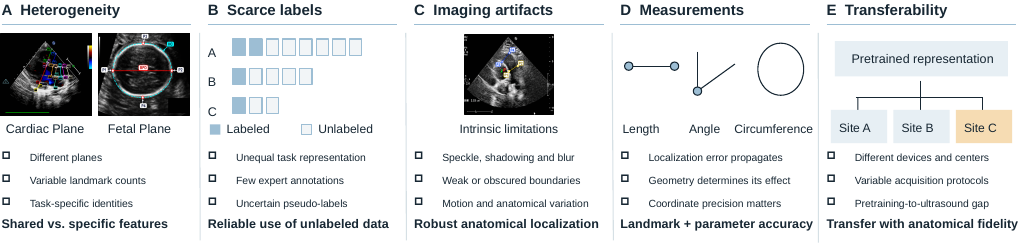}
\caption{Core intrinsic challenges for unified ultrasound biometry foundation models. Schematic overview of five major limitations for multi-task ultrasound biometry spanning prenatal, intrapartum and cardiac ultrasound. (A) Heterogeneity: inconsistent imaging planes, landmark definitions and task representations. (B) Scarce labels: sparse, imbalanced expert annotations and uncertain pseudo-labels. (C) Imaging artifacts: speckle, shadowing, blur and obscured anatomical boundaries. (D) Measurements: task-dependent geometric rules cause variable error propagation from landmark coordinates to biometric outputs. (E) Transferability: gaps between pretrained representations and ultrasound inputs plus cross-site/cross-device distribution shifts.}
\label{core_challenges}
\end{figure*}

\begin{itemize}
    \item \textbf{Heterogeneity of standard planes and landmark configurations:}
    Different biometric parameters are measured on distinct ultrasound standard planes, which vary substantially in anatomical content, orientation, spatial scale, and visual appearance. These differences extend beyond image appearance to the prediction targets themselves: measurement tasks require different numbers of landmarks, each with a specific anatomical identity and ordering convention. A unified model must therefore distinguish task-specific landmark semantics while retaining representations that can be shared across planes. Unrestricted feature sharing may introduce interference between anatomically dissimilar tasks, whereas excessive task specialization can limit knowledge transfer to tasks with few annotations. Balancing shared representation learning against task-specific anatomical requirements remains the central tension (\textbf{Fig.~\ref{core_challenges}A}).

    \item \textbf{Scarce annotations and imbalanced data availability:}
    Precise landmark annotation requires expert knowledge, and only a small subset of the available ultrasound images is labeled. Moreover, both labeled and unlabeled image counts differ substantially across standard planes, so learning opportunities are unequal across tasks. Training on pooled data can favor well-represented tasks, while models for underrepresented planes may overfit the limited annotated examples. Although unlabeled images offer additional training information, their availability does not guarantee useful supervision. Inaccurate pseudo-labels, in particular, can reinforce existing localization errors, and their reliability may differ between tasks. The task is, then, to exploit unlabeled data without amplifying prediction errors or allowing abundant tasks to dominate learning (\textbf{Fig.~\ref{core_challenges}B}).

    \item \textbf{Ultrasound artifacts and anatomical variability:}
    Speckle noise, acoustic shadowing, motion blur, and indistinct boundaries can weaken or remove the visual evidence needed to identify measurement landmarks. Differences in devices, acquisition settings, and probe orientation further alter the appearance of the same anatomical target. In obstetric examinations, fetal movement and anatomical occlusion complicate target identification, while changes in fetal size, posture, and appearance across gestational ages increase variability within a given standard plane. These factors can produce multiple plausible landmark locations or leave parts of the target anatomy poorly visible. Robust localization must consequently integrate local image evidence with anatomical context, without imposing geometric assumptions that fail to accommodate genuine anatomical variation (\textbf{Fig.~\ref{core_challenges}C}).

    \item \textbf{Spatial precision and measurement consistency:}
    The geometric requirements of biometry differ between parameter types. Length measurements depend on endpoint placement, angular measurements on the relative orientation of anatomical reference lines, and circumference measurements on the configuration used to reconstruct the target geometry. Comparable landmark errors can therefore produce quite different parameter errors, and minimizing average localization error alone does not explicitly ensure measurement consistency. Spatial discretization during heatmap prediction and coordinate decoding adds further localization error, particularly where fine anatomical detail is poorly resolved. Accurate biometry thus requires both precise landmark placement and preservation of the geometric relationships that define each parameter (\textbf{Fig.~\ref{core_challenges}D}).

    \item \textbf{Transferability across ultrasound domains:}
    Foundation models provide a basis for sharing visual representations, but pretraining does not by itself establish their suitability for precise ultrasound measurement. Representations learned from natural images or other imaging distributions must accommodate ultrasound-specific appearance and retain the spatial detail needed for landmark localization. Performance within one acquisition domain does not, moreover, establish robustness across devices, centers, or measurement protocols. A unified framework must therefore support useful transfer across tasks while remaining sensitive to domain-specific anatomical and acquisition characteristics (\textbf{Fig.~\ref{core_challenges}E}).
\end{itemize}

\textcolor{red}{These challenges raise one question. To what extent can a unified model use scarce, imbalanced annotations and heterogeneous unlabelled data to achieve reliable biometric measurement across ultrasound planes?} Answering it requires a common benchmark that considers task heterogeneity, annotation efficiency, and measurement accuracy within the same evaluation framework.

\subsection{Motivation}
To address these challenges, the Foundation Model Challenge for Ultrasound Biometry (FoundUS) was organized at MICCAI 2026. Specifically, the challenge provided a multi-center, multi-device dataset of 199,207 ultrasound images acquired at four clinical centers with six scanners, and was aimed at encouraging the development of a single model per submission that could perform concurrent landmark localization and parameter measurement across nine tasks, covering nine standard planes, 60 anatomical landmarks, and 20 biometric parameters. Rather than scoring each application in isolation, all submissions were evaluated under one protocol, which reports the accuracy of landmark localization and the error of the measurements derived from those landmarks as two separate outcomes, precisely because a comparable landmark error does not translate into a comparable parameter error. Thirty-one teams took part, and 3,029 submissions from 215 participants were assessed prior to the deadline, with the ten highest-ranked solutions retained for detailed analysis. In this paper, we present relevant information, review the methodologies, and conduct a detailed analysis of their results. Our aim is to foster interest in research exploring cross-domain representation sharing, annotation-efficient learning, and measurement-consistent evaluation for ultrasound biometry.

\section{Related Work}
\subsection{Related Challenges and Benchmarks}
ISBI and MICCAI challenges have provided standardized datasets and evaluation protocols for anatomical landmark localization, keypoint detection and tracking across diverse medical imaging applications. \textcolor{red}{The accompanying table summarizes 22 challenge editions or tracks spanning cardiac MRI, CT, X-ray, optical coherence tomography (OCT), ultrasound, endoscopic video, and surgical microscopy.} Their targets range from cardiac structures, vertebrae and craniofacial anatomy to teeth, fetal anatomy, ocular structures, surgical instruments and soft tissue. The benchmarks predominantly use 2D images and video frames, but also include 3D CT and MRI volumes, dental surface scans and paired imaging modalities. Reported dataset sizes range from hundreds of images or volumes to tens of thousands of frames; these counts are not directly comparable because they use different units. Landmark annotations range from two points in the AGE challenge to 53 in VISCERAL and CL-Detection 2024. The tasks also extend beyond point localization to segmentation, classification, biometric measurement, instrument detection, tracking, image registration and surgical performance assessment. Across successive editions, challenge design has broadened from task-specific localization towards evaluating data diversity, cross-centre generalization and computational efficiency. For example, later cephalometric challenges increased the number and diversity of annotated landmarks and incorporated runtime and memory use into evaluation, while IUGC progressed from segmentation-based intrapartum ultrasound analysis to direct localization of three anatomical landmarks for biometric estimation.

Alongside these general localization benchmarks, a related set of obstetric ultrasound challenges focuses specifically on deriving clinically relevant measurements from images and videos. These benchmarks cover circumferential measures, including head and abdominal circumference; distance-based measures, such as biparietal diameter, occipito-frontal diameter, femur length, cervical length and head–symphysis distance; and angular measures, particularly the angle of progression (AoP). Their associated datasets span Asia, Africa, Europe and the Americas and include both 2D images and ultrasound videos, with reported sizes ranging from 284 to more than 50,000 samples. Many established measurement pipelines use supervised segmentation to delineate anatomical structures before calculating the parameter. The A-AFMA challenge introduced landmark-based detection for distance estimation, and IUGC advanced from segmentation-based analysis of the pubic symphysis and fetal head to direct landmark localization for biometric estimation. In particular, IUGC 2025 adopted a semi-supervised design using data from 24 centres and focused on landmark-based AoP estimation, extending evaluation towards end-to-end measurement and cross-centre assessment. More recently, the ISBI 2026 Foundation Model Challenge for Ultrasound Image Analysis incorporated measurement-related tasks, including cervical length, AoP and femur length, within a broader multi-task benchmark. Together, these measurement-focused challenges extend the localization benchmarks described above towards clinically oriented parameters and increasingly diverse data and learning settings.

However, existing benchmarks remain fragmented across organs, clinical settings and measurement targets: many focus on a single parameter, use task-specific annotations and evaluation criteria, or derive measurements indirectly from segmentation. The MICCAI 2026 Foundation Model Challenge for Ultrasound Biometry (FoundUS) was designed to address this gap by bringing nine tasks across four clinical domains into a shared benchmark, with 34,658 labelled and 197,102 unlabelled images, 60 landmarks and 28 biometric parameters. Its multi-task, semi-supervised setting enables systematic evaluation of whether shared ultrasound representations can support landmark localization and clinically meaningful measurement across diverse anatomy and annotation regimes.

\begin{table*}[!t]
\centering
\caption{Summary of ISBI and MICCAI challenges involving landmark localization and related tasks. SV, surgical video; US, ultrasound.}
\label{tab:localization_challenges}
\scriptsize
\renewcommand{\arraystretch}{1.12}
\resizebox{\textwidth}{!}{%
\begin{tabular}{@{}l l l l l l@{}}
\toprule
\textbf{Conference} &
\textbf{Challenge} &
\textbf{Modality} &
\textbf{Data volume} &
\textbf{Landmarks} &
\textbf{Tasks} \\
\midrule
MICCAI 2012 & LV Landmark Detection & MRI & 200 cases & 6 &
Landmark localization. \\

ISBI 2014 & VISCERAL & CT and MRI & 391 volumes & 53 &
Landmark localization and segmentation. \\

MICCAI 2019/2020 & VerSe & CT & 374 scans & 26 &
Landmark localization and segmentation. \\

MICCAI 2024 & 3DTeethLand & CT & 340 cases & -- &
Landmark localization and segmentation.  \\

ISBI 2014 & CL-Detection & X-ray & 300 & 19 &
Landmark localization.  \\

ISBI 2015 & CL-Detection & X-ray & 400 & 19 &
Landmark localization.  \\

MICCAI 2023 & CL-Detection 2023 & X-ray & 600 images & 38 &
Landmark localization.  \\

ISBI 2023 & CEPHA29 & X-ray & 1,000 images & 29 &
Landmark localization.  \\

MICCAI 2024 & CL-Detection 2024 & X-ray & 700 images & 53 &
Landmark localization.  \\

MICCAI 2019 & AGE & OCT & 4,800 images & -- &
Classification and point localization.  \\

MICCAI 2026 & FIDO & OCT & 30 cases & -- &
Registration.  \\

MICCAI 2021 & SimSurgSkill & SV & 315 videos & -- &
Object detection and localization.  \\

MICCAI 2022 & SurgToolLoc & SV & 24,695 clips & -- &
Landmark detection and classification.  \\

MICCAI 2022 & SurgT & SV & 157 videos & -- &
Detection and tracking.  \\

MICCAI 2024 & PhaKIR & SV & 13 videos & -- &
Landmark detection and segmentation.  \\

MICCAI 2025 & ACOUSLIC-AI & US & 582 videos & N/A &
Classification, segmentation, and biometry.  \\

MICCAI 2023 & PSFHS & US & 5,101 images & N/A &
Segmentation and biometry.  \\

ISBI 2012 & BMFUI & US & 284 images & N/A &
Segmentation and biometry.  \\

ISBI 2025 & FUGC & US & 890 images & N/A &
Segmentation.  \\

ISBI 2021 & A-AFMA & US & -- & 2 &
Landmark detection. \\

MICCAI 2024 & IUGC 2024 & US & 774 videos & 4 &
Classification, segmentation, and biometry.  \\

MICCAI 2025 & IUGC 2025 & US & 32,022 images & 3 &
Landmark detection and biometry. \\

ISBI 2026 & FMc-UIA & US & 69,105 images & 7 &
Classification, segmentation, detection, and regression. \\
\bottomrule
\end{tabular}%
}
\end{table*}

\subsection{State-of-the-art Ultrasound Biometry}
Ultrasound biometry has evolved from manual caliper placement and contour tracing towards automated pipelines that combine plane recognition, anatomical localization, segmentation and measurement. This progression reflects a defining feature of the task: a measurement is meaningful only when the relevant anatomy is visible in an appropriate plane. Fetal-biometry guidelines therefore specify both the parameters to measure and the need for standardized acquisition and image-quality control. Early computational work compared fetal-structure segmentation methods, followed by automated head-circumference measurement in two-dimensional ultrasound. Deep-learning methods extended segmentation-based analysis to BPD, HC, AC and FL, including MFP-UNet and unified pipelines that combine U-Net or DeepLabv3+ segmentation with shape fitting and scale recovery. The approach has also been applied to first-trimester CRL and NT assessment using a conditional GAN, and extended to cine-loop workflows that integrate standard-plane recognition, structure segmentation, image-quality assessment and amniotic-fluid measurement. These systems reduce reliance on manual delineation, but their measurements remain dependent on appropriate plane selection and clear visualization of the target anatomy.

A complementary strategy predicts measurements from anatomical landmarks rather than segmenting entire structures. By locating clinically meaningful points, landmark-based methods can derive dimensions directly. BiometryNet, for example, uses a modified HRNet with Dynamic Orientation Determination to estimate fetal biometric landmarks, whereas other approaches combine landmark detection with view classification or video-based tracking. Related ultrasound work has explored Transformer-based U-Net models for infant hip landmarks and spatiotemporal graph convolution for echocardiographic landmarks. In echocardiography, deep-learning pipelines have progressed from CNN-based view recognition and chamber segmentation to video models for ejection-fraction estimation, U-Net-based LV segmentation for EF calculation, and automated GLS or broader anatomic and Doppler measurements. Together, these studies illustrate a shift from isolated, task-specific predictors towards integrated pipelines and models that use spatial, temporal and multimodal information. However, results across anatomy and modality do not establish transfer to fetal biometry. Generalization remains difficult because landmark datasets are comparatively limited, annotation conventions vary, and performance may change across scanners and clinical sites. A recent multi-device, multicentre fetal-biometry benchmark makes some of this domain shift measurable, while focusing on landmarks within pre-validated standard planes; automatic plane selection and raw ultrasound sweeps remain outside that evaluation.

The next step is therefore to evaluate whether methods can operate reliably across tasks, acquisition conditions and time, rather than only on curated images from a particular dataset. This requires linking plane recognition to localization and measurement, accounting for image quality and uncertainty, and exploiting temporal information when the view or anatomy changes during scanning. Still-image benchmarks cannot assess tracking or measurement continuity in video, while performance on one anatomical application cannot demonstrate transfer to another. In echocardiography, video-based EF estimation and automated multi-parameter measurement show how deep-learning systems can combine temporal or anatomical information with clinically interpretable outputs, but they do not resolve the generalization question for ultrasound biometry. These limitations motivate the Foundation Model Challenge for Ultrasound Biometry (FoundUS), listed as a MICCAI 2026 challenge. FoundUS provides a shared evaluation setting for ultrasound-biometry tasks; comparison under common challenge conditions can test whether foundation-model strategies and related advances generalize across tasks and reveal where reliability remains limited.

\begin{table*}[!t]
\centering
\caption{Deep-learning methods for ultrasound biometry and echocardiographic measurement.}
\label{tab:ultrasound_biometry_method}
\scriptsize
\renewcommand{\arraystretch}{1.12}
\resizebox{\textwidth}{!}{%
\begin{tabular}{@{}l l l l l@{}}
\toprule
\textbf{Ref.} &
\textbf{Measurement type} &
\textbf{Method type} &
\textbf{Method} &
\textbf{Biometry} \\
\midrule
Rueda et al., 2013
& Segmentation
& S
& Non-DL
& BPD, HC, AC and FL \\

van den Heuvel et al., 2018
& Segmentation
& S
& Non-DL
& HC \\

Xu et al., 2018
& Regression
& S
& MTL (ResNet50)
& Kidney, liver and spleen \\

Zhou et al., 2020
& Hybrid
& S
& U-Net
& AoP \\

Ghelich Oghli et al., 2021
& Segmentation
& S
& MFP-U-Net
& BPD, HC, AC and FL \\

Jafari et al., 2022
& Regression
& S
& U-LanD
& Left ventricular outflow tract (LVOT) \\

Bano et al., 2021
& Segmentation
& S
& CNN backbone
& BPD, OFD, HC, TAD, APAD, AC and FL \\

Avisdris et al., 2022
& Regression
& S
& Landmark
& BPD, HC, AC and FL \\

Sarker et al., 2023
& Segmentation
& S
& GAN
& CRL and NT \\

Slimani et al., 2023
& Segmentation
& S
& Mask R-CNN
& HC, BPD, AC, FL and amniotic fluid volume \\

Huang et al., 2024
& Regression
& S
& Transformer-based U-Net
& Infant hip landmarks \\

Li et al., 2024
& Regression
& S
& Echo-STG (CNN backbone)
& Left ventricular endocardium \\

Zhang et al., 2025
& Detection
& S
& YOLOv8
& Occiput--spine angle (OSA) \\

Di Vece et al., 2026
& Regression
& S
& BiometryNet
& BPD, HC, AC and FL \\

Bai et al., 2026
& Regression
& Semi-S
& TransUNet with USFM
& AoP and HSD \\

Bai et al., 2026
& Regression
& Semi-S
& TransUNet with USFM
& AoP \\

Zhang et al., 2018
& Segmentation
& S
& CNN
& Volumes; LV mass; EF; longitudinal strain \\

Ouyang et al., 2020
& Hybrid
& S
& CNN
& LV ejection fraction (LVEF) \\

Zhang et al., 2021
& Segmentation
& S
& Modified U-Net
& LV ejection fraction (LVEF) \\

Gensure et al., 2021
& Segmentation
& S
& Semiautomatic software
& LV global longitudinal strain \\

Kusunose et al., 2024
& Segmentation
& S
& CNN
& Aorta and left atrium; LV cavity and wall \\

Liu et al., 2024
& Segmentation
& S
& CNN
& LVEF \\

Sahashi et al., 2025
& Segmentation
& S
& EchoNet-Measurements
& 18 heart ultrasound parameters \\

Mitra et al., 2021
& Segmentation
& S
& CNN
& Systolic and diastolic function \\
\bottomrule
\end{tabular}%
}
\end{table*}

\section{Materials and Setup}
\subsection{The FoundUS Challenge}
The FoundUS Challenge focuses on foundation models for ultrasound biometry, bringing together approaches to anatomical landmark detection and measurement across multiple ultrasound tasks. By evaluating these methods within a shared framework, the challenge aims to advance accurate and generalizable approaches to ultrasound-based biometry. FoundUS is part of the thematic day “Trustworthy Medical Foundation Models: From Interpretability to Clinical Deployment,” which also features two workshops: “Stable Adaptation and Faithful Evaluation of Reasoning in Medical Foundation Models” (SAFER), led by Yasmeen George, and “Mechanistic Interpretability for Medical Foundation Models,” led by Ufaq Khan. The event leads and organizing members met to discuss the focus and scope of each event and coordinate the day’s plan, including its preliminary programme.

\subsubsection{Organization}
The FoundUS organizing team, led by Jieyun Bai, brought together an international group of researchers from the University of Auckland, Mohamed bin Zayed University of Artificial Intelligence, the University of Toronto, the University of Barcelona, the University of Sydney, Shenzhen University, and Case Western Reserve University. The team developed the Foundation Model Challenge for Ultrasound Biometry as a MICCAI 2026 challenge, with the goal of establishing a unified benchmark for automated measurement of more than 29 ultrasound parameters across prenatal, intrapartum, and routine adult imaging. They organized the challenge around a unified multi-task landmark detection task spanning nine ultrasound tasks and used \href{https://openreview.net/group?id=MICCAI.org/2026/Workshop/MWM&referrer=%5BHomepage%5D(%2F)}{OpenReview} to manage paper submissions. The \href{https://zenodo.org/records/19736827}{challenge proposal and overview} are available on Zenodo, and the competition is hosted on \href{https://www.codabench.org/competitions/15590/}{Codabench}. The \href{https://conferences.miccai.org/2026/en/SATELLITE-EVENTS.html}{MICCAI 2026 Satellite Events programme} lists FoundUS as a two-hour event, with \href{https://mwm2026.github.io/gu-biometry}{10 oral presentations and 24 posters}. \textcolor{red}{This challenge report follows the Biomedical Image Analysis Challenge (BIAS) reporting guideline \cite{maier2020bias}. A completed BIAS checklist is provided in the Supplementary Material.}

\subsubsection{Registration and Submission}

To access the challenge dataset, which was distributed under the CC BY-NC license, researchers were required to sign and return a data use agreement to the organizers. We also provided a baseline method on \href{https://github.com/lijiake2408/Foundation-Model-for-Ultrasound-Biometry}{GitHub} to help participants get started. Before the conference, participants were invited to develop fully automatic, multitask algorithms for ultrasound biometry. The training data were released on May 15, 2026. Participants could also use other publicly available datasets for training, provided that they documented this use in their algorithm descriptions.

Participants packaged their methods as Docker containers and submitted them to the \href{https://www.codabench.org/competitions/15590/}{Codabench platform} by August 1, 2026. Organizers were permitted to submit containers but were not eligible for prizes. The organizers evaluated the submissions locally using a hidden test set. Resubmissions were permitted only to address technical problems or bugs found during the initial evaluation. On September 1, 2026, the highest-ranking teams received their results so they could prepare presentations. The full results were announced on October 6, 2026, at the FoundUS Challenge Session at MICCAI. Awards recognized the top 10 teams by overall score, the top-ranked team in each task, and the recipients of the Best Paper, Best Presentation, and Best Poster awards. The session recording is available on \href{https://www.youtube.com/watch?v=xntGzr70KX8}{YouTube}. All algorithms developed for the challenge were subsequently made publicly available on \href{https://github.com/maskoffs/IUGC2024}{GitHub}.

After the conference, the encrypted test-set ground truth and evaluation tool were released, allowing participants, in principle, to evaluate their models without a preset limit on the number of runs. Participants were encouraged to report their methods and results in papers submitted through \href{https://equinocs.springernature.com/home}{OpenReview}, following the LNCS style guidelines; no page limit was imposed. Organizers first screened submissions for publication quality, after which each paper underwent single-blind review by at least three referees. In total, \href{https://papers.miccai.org/miccai-2026-sat/categories/#FoundUS} {31 papers} were accepted.

\subsubsection{Participants}
\textcolor{red}{A total of 82 teams (216 registered participants) completed the validation phase. In the testing phase, 31 teams (75 participants) submitted a successful test entry.} The validation results are available on the \href{https://www.codabench.org/competitions/15590/\#/results-tab}{challenge results page}. In the testing phase, 31 teams comprising 75 registered participants completed testing. Each team was permitted one successful test submission. The test results are available on the \href{https://www.codabench.org/competitions/17560/\#/results-tab}{challenge results page}. The top 10 teams across the nine tasks were T1--T10. Teams T1 and T5 were industry-based, while the remaining teams were affiliated with academic institutions. T5 ranked first in A4C, FF, and IVC; T9 in AOP; T10 in FA; T1 in HC and PLAX; and T2 in PSAX. In CL, first place was awarded to the team ranked 22nd overall. This team is based at Baylor College of Medicine and Texas Children's Hospital in the United States. A detailed description of its method is provided in \href{https://papers.miccai.org/miccai-2026-sat/paper/FoundUS_056.pdf}{its paper}.

\subsection{Dataset and Evaluation}
\subsubsection{Dataset}
The FoundUS challenge dataset comprises nine fetal ultrasound tasks: head circumference (HC), femur assessment (FA), angle of progression (AOP), cervical length (CL), fetal face (FF), and four fetal cardiac views (A4C, PLAX, PSAX, and IVC). Together, these tasks cover 29 measurement parameters and 60 anatomical landmarks. At the initial release, the dataset included 8,668 labelled images across the training, validation, and test sets (6,768/619/1,281), as well as 191,170 unlabelled training images. The task-specific labelled sample sizes were 999/215/285 for HC, 500/188/112 for FA, 727/62/250 for FF, 4,000/60/390 for AOP, 260/20/80 for CL, 108/20/71 for A4C, 87/26/58 for PLAX, 49/18/20 for PSAX, and 38/10/15 for IVC.  The obstetric task data (HC, FA, AOP, CL, and FF) were obtained from datasets made publicly available in previously published studies. The cardiac task data (A4C, PLAX, PSAX, and IVC) were retrospectively collected at Jinan University and Guangzhou Medical University in China. These retrospective data collections were approved by the relevant institutional review boards (No. 279A01 and No. KY-2026-201). The data were acquired using ultrasound systems from GE, Siemens, Philips, Esaote, Aloka, and ObEye. 

\begin{table*}[ht]
\centering
\caption{The nine FoundUS tasks, their landmark and measurement endpoints, and the initially released sample sizes.}
\label{tab:foundus_tasks}
\resizebox{\textwidth}{!}{%
\begin{tabular}{lccllll}
\hline
Tasks & Parameters & Landmarks
& Labelled (Train/Val./Test) & Unlabelled (Train)
& Source & Device \\
$N=9$ & $N=29$ & $N=60$ & $N=6{,}768/619/1{,}281$
& $N=191{,}170$ & $N=4$ & $N=13$ \\
\hline
HC & 2 & 4 & 999/215/285 & 33,480 &Netherlands and China & GE Voluson E8, 730, and ObEye \\

FA & 1 & 4 & 500/188/112 & 27,188 & Brazil and Netherlands&  Siemens Acuson, GE Voluson 730, Philips-EPIQ Elite and Pro-C60S\\

FF & 1 & 2 & 727/62/250 & 0 &  Spain & GE Voluson E6, S8, S10, and Aloka \\

AOP & 2 & 4 & 4,000/60/390 & 38,666 & China & ObEye and Esaote MyLab \\

CL & 1 & 2 & 260/20/80 & 23,230 & Spain & GE Voluson E8/E10 \\

A4C & 8 & 16 & 108/20/71 & 63,390 & China & Philips EPIQ CVx and GE Vivid E95 \\

PLAX & 11 & 22 & 87/26/58 & 1,281 & China & Philips EPIQ CVx and GE Vivid E95 \\

PSAX & 2 & 4 & 49/18/20 & 2,381 & China & Philips EPIQ CVx and GE Vivid E95 \\

IVC & 1 & 2 & 38/10/15 & 1,554 & China & Philips EPIQ CVx and GE Vivid E95\\
\hline
\end{tabular}
}
\end{table*}







We used a domain-specific manual annotation and quality-control pipeline involving nine professional annotators. For each anatomical or clinical domain, an experienced sonographer and a trained annotator performed the initial labelling, after which a senior specialist reviewed the annotations and adjudicated disagreements to promote consistency in landmark definitions and measurement conventions. Inter-observer variability was assessed using a randomly selected subset of 95 images, comprising 9--11 images from each of the nine tasks, which were independently labelled by three annotators. Landmark localization variability was quantified using pairwise mean radial error (MRE), defined as the Euclidean distance between corresponding landmark coordinates and averaged across landmarks within each image and then across images within each task. Agreement in the \(x\)- and \(y\)-coordinates was assessed using the two-way random-effects, absolute-agreement, single-measure intraclass correlation coefficient (ICC(2,1)); 95\% confidence intervals were obtained using image-cluster bootstrap resampling. Across the nine tasks, the mean task-level pairwise MRE ranged from 7.34 pixels for CL to 22.93 pixels for PSAX. Coordinate ICCs were high overall, with the lowest point estimates observed for IVC (\(x=0.916\), \(y=0.937\)) and PSAX (\(x=0.911\), \(y=0.979\)). IVC and PSAX also had the largest mean task-level pairwise MREs (19.38 and 22.93 pixels, respectively), while CL and FF had the smallest (7.34 and 8.90 pixels, respectively), indicating task-dependent variation in inter-observer localization agreement. Because ICCs were calculated separately for the raw image-coordinate axes, they should be interpreted alongside the Euclidean-distance-based MREs (Table~\ref{tab:interobserver-agreement}).

\begin{table*}[ht]
\centering
\caption{Inter-observer agreement across the nine ultrasound tasks. Pairwise MRE is the mean Euclidean distance between corresponding landmark coordinates, averaged across landmarks within each image and then across the 11 images per task. ICC values are two-way random-effects, absolute-agreement, single-measure ICCs (ICC(2,1)) calculated separately for the \(x\)- and \(y\)-coordinates. Parentheses indicate 95\% image-cluster bootstrap confidence intervals.}
\label{tab:interobserver-agreement}
\resizebox{\textwidth}{!}{%
\begin{tabular}{lcccccc}
\hline
Task
& 1--2 MRE (px)
& 1--3 MRE (px)
& 2--3 MRE (px)
& Mean MRE (px)
& ICC, \(x\) (95\% CI)
& ICC, \(y\) (95\% CI) \\
\hline
A4C   & 20.14 & 19.71 & 20.94 & 20.26 & 0.953 (0.898--0.980) & 0.990 (0.987--0.993) \\
AOP   & 16.48 & 11.85 & 18.83 & 15.72 & 0.980 (0.973--0.985) & 0.973 (0.958--0.982) \\
FA    & 17.71 & 13.57 & 18.83 & 16.70 & 0.995 (0.994--0.996) & 0.998 (0.996--0.999) \\
FF &  9.45 &  7.82 &  9.42 &  8.90 & 0.999 (0.999--1.000) & 0.985 (0.960--0.996) \\
CL  &  8.35 &  7.87 &  5.81 &  7.34 & 0.999 (0.999--1.000) & 0.997 (0.996--0.998) \\
HC    & 13.99 & 12.99 & 14.07 & 13.69 & 0.998 (0.995--0.999) & 0.995 (0.988--0.998) \\
IVC   & 14.09 & 22.65 & 21.41 & 19.38 & 0.916 (0.665-0.954) & 0.937 (0.798–0.984) \\
PLAX  & 13.96 & 14.89 & 15.48 & 14.78 & 0.982 (0.974--0.987) & 0.993 (0.988--0.996) \\
PSAX  & 21.46 & 23.00 & 24.32 & 22.93 & 0.911 (0.739-0.959) & 0.979 (0.965-0.986) \\
\hline
\end{tabular}
}
\end{table*}

\subsubsection{Evaluation Metrics}
Landmark localization accuracy was evaluated using the mean radial error (MRE), defined as the Euclidean distance between a predicted landmark and its corresponding reference point. For landmark \(k\), the localization error was calculated as
\begin{equation}
e_k = \left\|\hat{\mathbf{p}}_k - \mathbf{g}_k\right\|_2,
\end{equation}
where \(\hat{\mathbf{p}}_k\) and \(\mathbf{g}_k\) denote the predicted and reference coordinates, respectively. MRE was calculated as the mean of these point-to-point distances over all applicable landmarks in the evaluated dataset:
\begin{equation}
\mathrm{MRE} = \frac{1}{N}\sum_{k=1}^{N} e_k,
\end{equation}
where \(N\) is the total number of evaluated landmark pairs.

The accuracy of clinically derived ultrasound parameters was evaluated using the mean absolute error (MAE). For parameter \(j\), the absolute prediction error was defined as
\begin{equation}
d_j = \left|\hat{y}_j-y_j\right|,
\end{equation}
where \(\hat{y}_j\) is the predicted value and \(y_j\) is the corresponding manual reference measurement. MAE was calculated over all applicable parameter measurements:
\begin{equation}
\mathrm{MAE} = \frac{1}{M}\sum_{j=1}^{M} d_j,
\end{equation}
where \(M\) is the total number of evaluated predicted-reference parameter pairs.

\subsubsection{Ranking}
We ranked participating teams using a three-step procedure based on the mean radial error (MRE) and mean absolute error (MAE) across the nine tasks. First, for each task and metric, raw scores were normalized across teams using min--max normalization. Because lower errors indicate better performance, the normalized score for team \(i\), task \(j\), and metric \(m\) was calculated as
\begin{equation}
s_{i,j}^{(m)} =
\frac{x_{i,j}^{(m)}-\min_{k} x_{k,j}^{(m)}}
{\max_{k} x_{k,j}^{(m)}-\min_{k} x_{k,j}^{(m)}},
\end{equation}
where \(x_{i,j}^{(m)}\) is the raw score of team \(i\) on task \(j\) for metric \(m \in \{\mathrm{MRE},\mathrm{MAE}\}\), and the minimum and maximum are taken across all teams with valid scores for that task and metric. Thus, the best and worst scores for each task and metric map to 0 and 1, respectively, with intermediate scores distributed linearly between them.

Second, for each team, normalized scores were averaged across the nine tasks separately for MRE and MAE:
\begin{equation}
S_i^{(m)} = \frac{1}{9}\sum_{j=1}^{9} s_{i,j}^{(m)},
\qquad m \in \{\mathrm{MRE},\mathrm{MAE}\}.
\end{equation}

Finally, the two dimension scores were combined using equal weights to obtain the overall score:
\begin{equation}
S_i^{\mathrm{final}} =
0.5\,S_i^{(\mathrm{MRE})} + 0.5\,S_i^{(\mathrm{MAE})}.
\end{equation}
Teams were ranked in ascending order of \(S_i^{\mathrm{final}}\), with lower scores indicating better overall performance. 

\begin{figure*}[t]
	\centering
\includegraphics{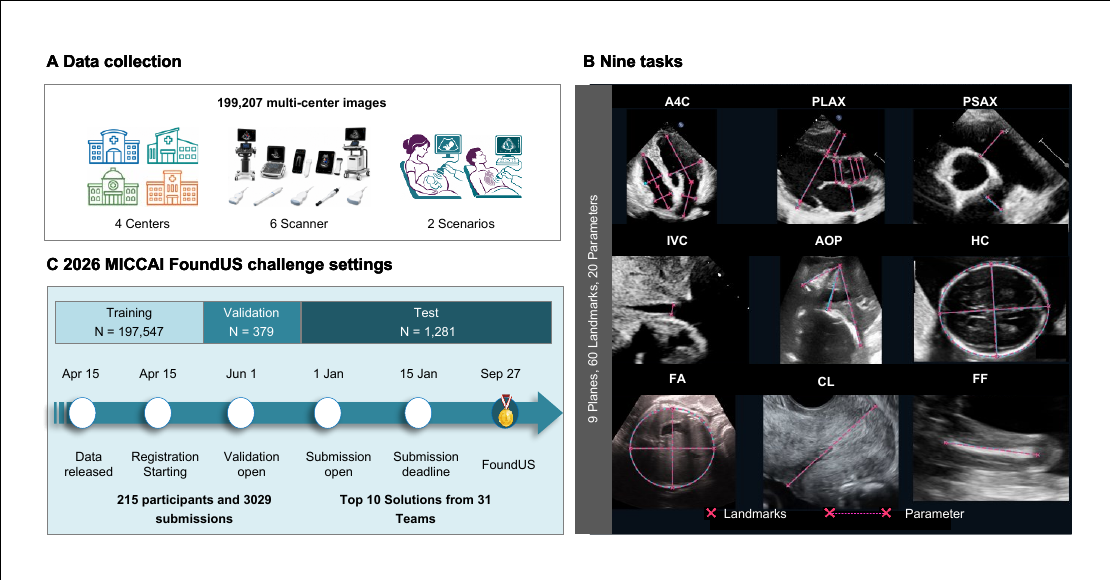}
\caption{\textbf{Overview of the 2026 MICCAI FoundUS Challenge.}
  \textbf{(A)} The dataset comprises 199,207 ultrasound images acquired
  at four centers using six scanners across two clinical settings,
  cardiac and obstetric ultrasound.
  \textbf{(B)} Representative images for the nine tasks
  (A4C, PLAX, PSAX, IVC, AOP, HC, FA, CL, and FF), covering
  60 anatomical landmarks and 20 measurement parameters.
  Crosses mark landmarks, and dashed lines and contours illustrate
  the corresponding measurements.
  \textbf{(C)} The dataset was split into training ($N=197{,}547$),
  validation ($N=379$), and test ($N=1{,}281$) sets.
  The panel also shows the challenge timeline and participation
  statistics, with 215 participants and 3,029 submissions.
  The ten highest-ranked solutions were selected from 31 teams.}
\label{Figure0}
\end{figure*}

\section{Survey of Methods}
\subsection{Description of the FoundUS Methods}

The FoundUS challenge leaderboard included ten teams from institutions across China, Finland, Denmark, the United Kingdom, Russia, Canada, and Macao. AIATELLA Oy (T1) achieved the highest overall rank, followed by Fudan University (T2) and the University of Copenhagen (T3). The remaining teams were affiliated with the University of Nottingham (T4), Alpha Intelligence Manifolds, Inc. (T5), Shenzhen University (T6), AXXX (T7), Macao Polytechnic University (T8), Concordia University (T9), and Hangzhou Dianzi University (T10). The teams’ best-performing tasks varied, with T1 leading in HC and PLAX, T2 in PSAX, T5 in A4C, FF, and IVC, T8 in AOP, and T10 in FA. Further details of each team’s approach are provided in the following sections.

\begin{table*}[ht]
\centering
\caption{Challenge leaderboard results}
\label{tab:challenge-leaderboard}
\begin{tabular}{lllll}
\hline
Team & Affiliation & Overall rank & Best-performing tasks & Reference \\
\hline
T1  & AIATELLA Oy, Finland                          & 1  & HC and PLAX       & \href{https://papers.miccai.org/miccai-2026-sat/FoundUS_100.html}{Agrawal et al. (2026)} \\
T2  & Fudan University, China                        & 2  & PSAX              & \href{https://papers.miccai.org/miccai-2026-sat/FoundUS_016.html}{Ma et al. (2026)} \\
T3  & University of Copenhagen, Denmark              & 3  & --                & \href{https://papers.miccai.org/miccai-2026-sat/FoundUS_122.html}{Ruiz-Molsgaard et al. (2026)} \\
T4  & University of Nottingham, United Kingdom       & 4  & --                & \href{https://papers.miccai.org/miccai-2026-sat/FoundUS_078.html}{Zhang et al. (2026)} \\
T5  & Alpha Intelligence Manifolds, Inc., China      & 5  & A4C, FF, and IVC   & \href{https://papers.miccai.org/miccai-2026-sat/FoundUS_XXX.html}{Lin et al. (2026)} \\
T6  & Shenzhen University, China                     & 6  & --                & \href{https://papers.miccai.org/miccai-2026-sat/FoundUS_XXX.html}{Wu et al. (2026)} \\
T7  & AXXX, Russia                                   & 7  & --                & \href{https://papers.miccai.org/miccai-2026-sat/FoundUS_102.html}{Semenkov et al. (2026)} \\
T8  & Macao Polytechnic University, China             & 8  & AOP                 & \href{https://papers.miccai.org/miccai-2026-sat/FoundUS_068.html}{Duan et al. (2026)} \\
T9  & Concordia University, Montreal, Canada           & 9  & --              & \href{https://papers.miccai.org/miccai-2026-sat/FoundUS_046.html}{Rasaee et al. (2026)} \\
T10 & Hangzhou Dianzi University, China               & 10 & FA                & \href{https://papers.miccai.org/miccai-2026-sat/FoundUS_086.html}{Li et al. (2026)} \\
\hline
\end{tabular}
\end{table*}

\subsubsection{Baseline (B)}
The baseline uses an end-to-end, multi-task encoder--decoder architecture for fetal ultrasound landmark localization. Each image is resized to \(518 \times 518\) pixels and processed by a frozen DINOv2 ViT-S/14 encoder pretrained on LVD-142M. Features from transformer blocks 3, 7, and 11 are reshaped into \(37 \times 37\) feature maps and fused by a Feature Pyramid Network (FPN), which projects them to 256 channels and combines them through lateral connections and top-down addition. The fused features are routed to the decoder corresponding to the input task; each decoder incorporates Coordinate Attention and progressively upsamples the features to generate \(K\) landmark heatmaps at \(64 \times 64\) resolution. The model is trained using Smooth L1 loss between sigmoid-activated predictions and Gaussian target heatmaps with \(\sigma=1.8\) pixels, with task-specific loss weights of 2.5 for fetal femur, head circumference (HC), and parasternal short-axis view (PSAX), 2.0 for apical four-chamber view (A4C), 1.5 for fetal ultrasound cervical length (FUCL) and inferior vena cava (IVC), and 1.0 for PLAX, femur assessment (FA), and angle of progression (AOP). Data are divided into task-stratified training and validation sets at an 80:20 ratio. Training images are augmented by random brightness and contrast adjustment (\(p=0.2\)) and Gaussian noise (\(p=0.1\)), then normalized using ImageNet statistics; validation images are normalized without augmentation. A uniform task sampler balances batch selection across the nine tasks. Optimization uses AdamW with a base learning rate of \(1\times10^{-4}\), multiplied by 10 for decoder heads, betas of \((0.9,0.999)\), and weight decay of 0.1, together with cosine annealing (\(T_{\max}=35\), \(\eta_{\min}=1\times10^{-6}\)). Training uses a batch size of 4 for up to 35 epochs, with early stopping (patience 15) based on average validation MRE and a minimum improvement threshold of 0.01. At inference, landmark coordinates are decoded from each heatmap by locating its maximum response and mapped from heatmap coordinates to the original image dimensions.

\subsubsection{T1}
They developed a unified two-stage landmark detection framework for all nine ultrasound biometry tasks. First, a DINOv2 ViT-B/14 encoder was further self-supervised on the deduplicated challenge unlabeled set using DINO CLS-token distillation, with only the final two Transformer blocks and normalization layer updated. The resulting encoder was fine-tuned using task-uniform batches and task-specific convolutional heatmap heads selected according to the task identifier. Each 518 × 518 input image produced 64 × 64 Gaussian heatmaps for the required landmarks and was optimized with sigmoid heatmap mean squared error. Training used AdamW with separate learning rates for the encoder and heads, linear warm-up followed by cosine annealing, keypoint-aware affine transformations, and ultrasound-oriented photometric augmentation. The final system ensembled seven checkpoints comprising five standard models, one head-circumference (HC)-oriented model trained with stronger zoom-out augmentation, and one HC-head refinement model. At inference, predictions from three image scales were inverse-warped and averaged in heatmap space before sub-pixel decoding through an intensity-weighted local centroid. Task-specific coordinate fusion was then applied across ensemble families, followed by bounded anatomical postprocessing, including ellipse-consistency projection for fetal abdomen and HC landmarks, a size-gated HC scale adjustment, and outlier-controlled inferior vena cava length calibration.

\subsubsection{T2}
They proposed USBiomWorld, a biometry-aware world model for unified landmark-based ultrasound measurement across nine tasks. The framework used a shared encoder initialized from USFM and pretrained on approximately 191{,}170 unlabelled ultrasound video frames using three complementary objectives. Masked observation modelling reconstructed randomly masked spatiotemporal tube tokens using an \(L_2\) loss. Latent state transition modelling predicted future latent representations from consecutive-frame context using a cosine-similarity objective with stop-gradient targets. Geometry-conditioned state anchoring projected image representations onto task-specific descriptors derived from landmark coordinates, distances, angles, scale ratios, and measurement relationships. The pretrained encoder was subsequently coupled with a U-Net-style decoder and task-specific heatmap heads for supervised landmark localization. Images were resized to \(512 \times 512\) pixels and normalized using ImageNet statistics, while landmark heatmaps were supervised using Gaussian targets (\(\sigma=4\)) and an \(L_2\) loss. Training augmentations included random rotation and scaling, gamma correction, noise injection, and contrast adjustment. The model was optimized using AdamW with an initial learning rate of \(1\times10^{-4}\). At inference, landmark coordinates were decoded by taking the argmax of each predicted heatmap, rescaled to the original image resolution, and used to calculate task-specific biometric measurements. For fetal abdominal images, an additional geometric constraint enforced the perpendicular bisection of the two predicted diameter lines.

\subsubsection{T3}
They employed a shared ConvNeXt-Base encoder initialized with DINOv3 self-supervised weights and jointly fine-tuned with nine task-specific feature pyramid network (FPN) heads for landmark heatmap regression. The encoder generated four hierarchical feature maps at strides of 4, 8, 16, and 32. Each FPN head projected these maps to 128 channels and fused them through a top-down upsampling pathway with convolutional refinement, producing one \(64 \times 64\) heatmap for each task-specific landmark. Input images were resized to \(512 \times 512\) pixels and normalized using ImageNet statistics. Gaussian heatmaps with a standard deviation of 1.8 pixels served as targets, and training used weighted sigmoid heatmap mean squared error, task-uniform sampling, and AdamW with differential learning rates for the encoder and task heads. The training strategy combined photometric perturbations with model-specific geometric augmentation, safe task-dependent cropping, and synthetic split-screen crops. Selected checkpoints were further refined through two rounds of similarity-based pseudo-labelling, using two unlabelled samples per task in each round. Final predictions were obtained from a 14-checkpoint ensemble comprising five-fold models from two training configurations and four-fold models from a third configuration. Per-channel heatmaps were min--max normalized and averaged before top-five voting, in which spatially consistent peak candidates were clustered to estimate landmark coordinates. Post-processing corrected implausibly collapsed landmark pairs through constrained candidate reassignment, enforced task-specific endpoint ordering, and applied a geometric safety check to paired measurements in A4C, fetal abdomen, and head circumference images.

\subsubsection{T4}
They proposed UniUSB, a parameter-efficient unified framework for multi-domain ultrasound landmark detection. The method used a frozen DINOv3 ViT-L/16 backbone adapted with rank-16 low-rank adaptation (LoRA) modules, together with a learnable task-specific prototype added as a channel-wise residual to the shared feature map. A lightweight task-specific heatmap head generated \(128 \times 128\) landmark heatmaps, supervised using Gaussian targets (\(\sigma=3.6\)) and Adaptive Wing loss. Five task-stratified folds were trained using AdamW, affine and intensity augmentations, linear warm-up, and cosine learning-rate decay. To exploit unlabelled data, fixed pseudo-labels were generated from the consensus of five fold models evaluated on four deterministic photometric views. Pseudo-label reliability was assessed using heatmap confidence, inter-fold disagreement, view sensitivity, and ensemble-member dispersion. These measures were calibrated using labelled out-of-fold predictions and used to select pseudo-labels within acquisition-source groups. The selected pseudo-labels were incorporated through labelled-anchored fine-tuning with a gradually increased pseudo-label loss weight. For fetal abdominal measurements, a separate rank-8 private adapter was optimized while the source model remained frozen; this procedure incorporated pseudo-label quality filtering, geometric validity checks, output distillation, and residual regularization to limit degradation in the clinical parameter. At inference, sigmoid heatmaps from the five fold-specific models and four photometric views were averaged before a single DARK-based sub-pixel decoding step; the inferior vena cava task used only the original image view. The predicted coordinates were then mapped back to the original image resolution.

\subsubsection{T5}
They developed a unified transformer-based framework for the nine landmark localization tasks. The model used a DINOv2 ViT-B/14 backbone fine-tuned end to end, and fused token representations from four Transformer blocks through an RF-DETR-style C2f neck to form a shared spatial memory. Each task was represented by an instance query and a set of task-specific landmark queries, initialized from the mean shape of a PCA model fitted to normalized training annotations. The queries were processed by a shared three-layer cross-attention decoder, followed by a lightweight task-specific self-attention refinement module. Landmark coordinates were estimated using a three-stage GEO-SHAPE-FINE readout. First, global coordinates were obtained by correlating landmark queries with the shared memory and applying soft-argmax. Next, a PCA-constrained shape estimate was aligned to these coordinates using a similarity transform and fused with the global estimate. Finally, local stride-four features sampled along measurement axes were used to predict bounded coordinate offsets. The 28 clinical parameters, including distances, circumferences, and angle of progression, were differentiably derived from the predicted landmarks and incorporated directly into the objective, alongside landmark, heatmap, confidence, derived-box, supportive-geometry, anatomical-constraint, and shape-subspace losses. Training consisted of a supervised stage followed by mean-teacher semi-supervised learning with clean and geometrically perturbed unlabelled views, confidence-weighted pseudo-label distillation, absence supervision for tasks not present in an image, and anatomy-consistency constraints. Images were letterboxed to \(518 \times 518\) pixels, and training augmentations included geometric and photometric transformations, mosaic augmentation, and flipping. At inference, predictions from three rotated views were mapped back to the original image space and averaged. For head circumference and fetal abdomen, landmarks were additionally reconstructed from a consensus ellipse fitted across the augmented predictions.

\subsubsection{T6}
They developed a unified multi-task keypoint regression framework based on DINOv2 ViT-S/14 and ViT-B/14 encoders, each coupled with lightweight task-specific convolutional heatmap heads. Input images were resized to \(518 \times 518\) pixels, normalized using ImageNet statistics, and processed by a shared transformer encoder. The resulting patch-token features were reshaped into two-dimensional feature maps for heatmap prediction. Each task-specific head generated \(64 \times 64\) landmark heatmaps supervised using Gaussian targets. The training objective combined sigmoid heatmap mean squared error with a DSNT-based SmoothL1 coordinate loss. Task imbalance was addressed using inverse square-root task-frequency weighting. Optimization used AdamW with differential learning rates for the encoder and task heads, warm-up, cosine decay, mixed-precision training, and gradient clipping. The first training phase used labelled data with photometric augmentation, including brightness and contrast adjustment, gamma transformation, CLAHE, blur, and noise. In the second phase, a Mean Teacher strategy was adopted: an exponential moving average teacher generated heatmaps from weakly augmented unlabelled images, while the student learned from strongly augmented views using confidence-masked consistency supervision. The final system ensembled four checkpoints corresponding to ViT-S and ViT-B models from the supervised and semi-supervised stages. At inference, five rotated views of each test image were evaluated; the resulting heatmaps were inverse-transformed and averaged across models and views. Landmark coordinates were then extracted once using DARK-style sub-pixel decoding and mapped back to the original image resolution.

\subsubsection{T7}
They developed a unified multi-task landmark-localization framework based on fully fine-tuned DINOv2 ViT-B/14 and ViT-L/14 encoders with task-specific prediction heads. Input images were converted to RGB, letterboxed to square dimensions while preserving their aspect ratios, and normalized using ImageNet statistics; predicted coordinates were subsequently mapped back to the original image space. The framework incorporated four complementary localization formulations. DSNT estimated coordinates using spatial expectations and Gaussian-map regularization. Residual log-likelihood estimation (RLE) modeled normalized coordinate residuals using a learned scale and an affine-coupling flow. Spatial SimCC formulated horizontal and vertical localization as Gaussian-soft-label classification over 512 bins. A dual RLE--SimCC head additionally encouraged agreement between the two coordinate estimates. All component models were trained jointly across the nine tasks using task-homogeneous mini-batches and temperature-based task sampling to mitigate the dominance of larger datasets. Training used AdamW, cosine annealing, mixed-precision computation, task-specific learning rates, geometric and photometric augmentation, and task-specific validation-based checkpoint selection. Final predictions were obtained using a hierarchical ensemble of 17 checkpoints organized into three equally weighted blocks: eight models providing diversity in localization formulation, decoder resolution, augmentation, and sampling; six RLE prediction sets providing diversity in training partitions and initialization; and four models providing encoder-capacity and multiscale diversity. For the multiscale block, each model processed images at resolutions of 462, 518, and 574 pixels, and the coordinate-wise median across scales was used. All predictions were mapped to the original image space before within-block averaging and final fusion across blocks. For A4C and PSAX, landmark pairs were additionally reordered according to the prescribed superior--inferior convention.

\subsubsection{T8}
They proposed LandWorld, a two-stage foundation-model framework for unified ultrasound landmark detection and biometry. A shared UltraFedFM ViT-B/16 encoder was fine-tuned across nine tasks and coupled with lightweight task-specific heatmap heads that generated one \(96 \times 96\) heatmap per landmark, together with auxiliary segmentation heads for datasets with public segmentation annotations. The supervised objective combined a foreground-weighted Adaptive Wing loss for heatmap prediction, an \(L_1\) loss on clinical parameters differentiably derived from soft-argmax landmark coordinates, and binary cross-entropy and Dice losses for auxiliary segmentation. Clinical measurements were computed in closed form from task-specific landmark subsets, including distances, angle of progression, and Ramanujan-approximated ellipse circumferences for head and abdominal biometry. Training incorporated the challenge data and public landmark and segmentation datasets, with the shared encoder initialized from the UltraFedFM ultrasound foundation model. In the second stage, the supervised model initialized a Mean Teacher framework in which the teacher processed weakly augmented images and the student processed strongly augmented views. Semi-supervised learning combined target-specific feature consistency with domain-balanced feature consistency across cervical, prenatal, intrapartum, and adult cardiac domains. In addition, landmark-aware latent world modelling used teacher heatmap peaks to identify and mask landmark-related patch tokens; a lightweight predictor reconstructed their latent representations from visible contextual tokens and positional embeddings under SmoothL1 supervision. At inference, the world-modelling predictor and EMA teacher were removed, leaving a single student network to generate landmark heatmaps, decode them into coordinates, and map the predictions back to the original image geometry.

\subsubsection{T9}
They developed a unified coarse-to-fine landmark-regression framework for nine heterogeneous ultrasound biometry tasks. The framework used a shared DINOv3 ViT-B/16 encoder, with task identity routing features through task-specific feature pyramid necks, context-local adapters, and localization heads within a single model checkpoint. Input images were converted to RGB, letterboxed to a square while preserving their aspect ratio, and normalized using ImageNet statistics. The corresponding scale and padding parameters were retained to map predictions back to the original image geometry. The network generated landmark heatmaps, from which differentiable soft-argmax was used to estimate landmark coordinates. Generic tasks used learned subpixel offset refinement, whereas task-specific decoders incorporated cardiac graph refinement for A4C, compact-structure refinement for head circumference, band-oriented endpoint refinement for IVC, and segment-oriented refinement for FUGC. Training combined Gaussian heatmap supervision using mean squared error (MSE) with an \(L_1\) coordinate loss, supplemented by task-dependent measurement-consistency and geometric losses for anatomically constrained measurements. The model was initialized with publicly available DINOv3 weights and warm-started from an earlier multitask checkpoint, then optimized using AdamW with cosine learning-rate decay, mixed-precision training, and exponential moving-average (EMA) parameter tracking. Training augmentation was limited to brightness and contrast perturbations and Gaussian noise. At inference, a single EMA checkpoint processed each full image without test-time augmentation, ensembling, or manual post-processing. The predicted coordinates were mapped back to the native image space and exported in the required task-specific landmark order.

\subsubsection{T10}
They proposed CAMS, a coordinate-aware multi-task semi-supervised framework for landmark localization across nine ultrasound biometry tasks. A DINOv2 ViT-S/14 encoder, pretrained using self-supervision on LVD-142M, was shared across tasks to extract patch-level representations. Each task had an independent decoder comprising bilinear upsampling, coordinate-grid injection, squeeze-and-excitation attention, and residual refinement blocks to generate landmark heatmaps. A task-specific differentiable spatial-to-numerical transform (DSNT) with learnable temperature converted each heatmap into continuous subpixel coordinates by applying spatial softmax and computing the expectation over a normalized coordinate grid. Images were enhanced using contrast-limited adaptive histogram equalization (CLAHE) in the LAB colour space, resized to \(518 \times 518\) pixels, and normalized using ImageNet statistics. The model was trained using a Mean Teacher framework. The student was optimized with weighted heatmap mean squared error (MSE) and coordinate MSE losses, with spatial weighting to emphasize Gaussian peak regions and a progressively decaying Gaussian perturbation applied to landmark coordinates. The teacher parameters were updated as an exponential moving average (EMA) of the student parameters and were used to generate pseudo-heatmaps for unlabelled images. Unsupervised heatmap-consistency loss was applied only to landmark channels exceeding an epoch-dependent confidence threshold, which increased from 0.5 to 0.85. This consistency term was combined with inverse task weighting and a Gaussian ramp-up schedule. Training used task-balanced sampling, AdamW with layer-specific learning rates, OneCycle cosine scheduling, and synchronized geometric and photometric augmentation. At inference, the EMA teacher performed a single forward pass on each full image without test-time augmentation or ensembling, and the predicted coordinates were mapped back to the original image space.
\subsection{Survey of the FoundUS Methods}
Within FoundUS, participating teams primarily developed deep-learning methods for landmark localization and clinical-parameter estimation. Their approaches varied in preprocessing, network architecture, loss functions, data augmentation, training strategy and post-processing. We compare the methods across these aspects to summarize the design choices represented in the submissions. Tables~\ref{tab:top10-architecture} and~\ref{tab:top10-preprocessing} provide an overview of the reported architectures, training strategies, losses and implementation details.

\begin{table*}[!ht]
\centering
\caption{Summary of preprocessing, outputs, data augmentation, external data, pretrained models, post-processing and optimizers reported by the ten leading teams. Abbreviations for augmentation methods: GA, geometric augmentation (affine transformation, rotation, scaling, translation, shear, flipping and/or random cropping, as specified for each team); BC, brightness/contrast adjustment; GJ, gamma jitter or correction; NO, noise augmentation (Gaussian or speckle noise); BL, blur augmentation; CJ, ColorJitter; CL, CLAHE; MO, mosaic augmentation; CD, coarse dropout; SSA, split-screen augmentation; TTA, test-time augmentation. RN, resizing and normalization; HC, head circumference; FA, fetal abdomen; IVC, inferior vena cava; DARK, distribution-aware coordinate representation of keypoints; DSNT, differentiable spatial to numerical transform. Ten Datasets include IUGC; EchoNet-LVH; Unity-LV; HC18; PSFHS; FOCUS; CardiacUDC; CAMUS; FETAL\_PLANES; and CAMEO.}
\label{tab:top10-preprocessing}
\fontsize{7}{8}\selectfont
\setlength{\tabcolsep}{3pt}
\renewcommand{\arraystretch}{1.15}
\resizebox{\textwidth}{!}{%
\begin{tabular}{@{}clllllll@{}}
\toprule
\textbf{Team}
& \textbf{Preprocessing}
& \textbf{Output}
& \textbf{Data augmentation}
& \textbf{External data}
& \textbf{Pretrained model}
& \textbf{Post-processing}
& \textbf{Optimizer} \\
\midrule

T1
& RN 518
& 64
& GA; BC; GJ; NO; BL
& \href{https://www.nature.com/articles/s41598-026-47854-3}{FMB}
& DINOv2 ViT-B
& Scale TTA; gated HC ellipse-scale correction; length-preserving FA/HC geometry projection; gated IVC length calibration
& AdamW \\

T2
& RN 256
& 64
& GA; GJ; NO; BC
& None
& USFM
& Enforce perpendicular bisection between landmark pairs for FA
& AdamW \\

T3
& RN 512
& 64
& GA; BC; NO; GJ; SSA
& None
& DINOv3
& Ensemble smoothing; collapsed-pair correction; rule-based pair ordering; cross-pair mirror safety net for A4C, FA and HC
& AdamW \\

T4
& RN 512
& 128
& GA; BC; NO
& None
& DINOv3
& Photometric TTA; five-checkpoint heatmap ensemble; DARK-style sub-pixel decoding
& AdamW \\

T5
& RN 518
& 64
& GA; BC; MO
& None
& DINOv2 ViT-B
& Confidence-based task rerouting; rotational TTA; ellipse-consensus processing for HC and FA
& AdamW \\

T6
& RN 518
& 64
& BC; GJ; CL; BL; NO
& None
& DINOv2 ViT-S/B
& Four-checkpoint ensemble; rotational TTA; heatmap averaging and DARK decoding
& AdamW \\

T7
& RN 518
& 64
& GA; BC; GJ; NO; CL; BL
& None
& DINOv2 ViT-B/L
& N/A
& AdamW \\

T8
& RN 512
& 96
& GA; BC; GJ; NO
& Ten datasets
& UltraFedFM
& Heatmap peak extraction; coordinate rescaling; closed-form computation of clinical parameters
& AdamW \\

T9
& RN 512
& 128
& BC; NO
& None
& DINOv3
& N/A
& AdamW \\

T10
& RN 518
& 64
& GA; CJ; BL; NO; CD
& None
& DINOv2 ViT-S
& DSNT spatial expectation for sub-pixel coordinates; coordinate rescaling
& AdamW \\

\bottomrule
\end{tabular}%
}
\end{table*}

\begin{table*}[!ht]
\centering
\caption{Comparison of model architectures, training strategies and loss functions reported by the ten leading teams. S, supervised learning; Semi-S, semi-supervised learning; Semi-S (pseudo-label), semi-supervised learning using pseudo-labels generated for unlabeled data; Self, self-supervised learning; FT, fine-tuning; IS, inference stack; Adapter, task-specific adapter adjustment; USFM, ultrasound foundation model; UltraFedFM, ultrasound federated foundation model; FPN, feature pyramid network; MSE, mean-squared error; DSNT, differentiable spatial to numerical transform; RLE, residual log-likelihood estimation; SimCC, separate coordinate classification.}
\label{tab:top10-architecture}
\fontsize{7}{8}\selectfont
\setlength{\tabcolsep}{3pt}
\renewcommand{\arraystretch}{1.15}
\resizebox{\textwidth}{!}{%
\begin{tabular}{@{}cllll@{}}
\toprule
\textbf{Team}
& \textbf{Learning strategy}
& \textbf{Architecture}
& \textbf{Loss functions}
& \textbf{Ensemble} \\
\midrule

T1
& 2S (Self + FT)
& DINOv2 encoder with heatmap heads
& Self-distillation cross-entropy; sigmoid heatmap MSE
& 7 checkpoints; three model families \\

T2
& 2S (Self + FT)
& USFM encoder with heatmap heads
& Masked-reconstruction $L_2$; future-state prediction cosine-similarity; geometry-anchoring masked $L_2$; landmark heatmap $L_2$
& None \\

T3
& 2S (S + Semi-S (pseudo-label))
& ConvNeXt encoder with FPN heatmap heads
& Weighted heatmap MSE
& Three models \\

T4
& 3S (S + Semi-S (pseudo-label) + Adapter)
& DINOv3 encoder with heatmap heads
& Adaptive Wing loss; distillation loss; adapter regularization loss
& Five fold\\

T5
& 3S (S + Semi-S + IS)
& DINOv2 encoder with task-specific modules and a three-stage coordinate readout
& landmark, clinical measurement, heatmap cross-entropy, focal confidence, derived-box, supportive-geometry, anatomy-constraint, sign, shape-consistency, pseudo-label distillation and warped-view anatomy losses
& None \\

T6
& 2S (S + Semi-S)
& DINOv2 encoders with heatmap heads
& Sigmoid heatmap MSE; soft-argmax coordinate Smooth-$L_1$; confidence-masked teacher--student heatmap MSE consistency
& 4 checkpoint ensemble with 5 angle rotational TTA and DARK decoding\\

T7
& 1S (S)
& DINOv2 encoders with DSNT, RLE, spatial SimCC and dual RLE--SimCC heads
& Coordinate Smooth-$L_1$; Jensen--Shannon regularization; residual negative log-likelihood; Gaussian soft-label cross-entropy; branch-agreement Smooth-$L_1$
& 17-checkpoint, three-block ensemble\\

T8
& 2S (S + Semi-S)
& UltraFedFM encoder with a heatmap head and a segmentation head
& Adaptive Wing loss; clinical-parameter $L_1$; binary cross-entropy; Dice loss; target-specific consistency; domain-balanced consistency; landmark-aware world-modelling Smooth-$L_1$
& None \\

T9
& 1S (S)
& DINOv3 encoder with heatmap heads
& Heatmap MSE; coordinate $L_1$; measurement-consistency loss; fetal-femur shaft loss; FUGC segment loss; IVC band loss
& None \\

T10
& 1S (Semi-S)
& DINOv2 encoder with heatmap heads
& Weighted heatmap MSE; coordinate MSE; confidence-masked student--teacher heatmap MSE consistency
& None \\

\bottomrule
\end{tabular}%
}
\end{table*}

\subsubsection{Proprocessing and Data Augmentation}

Preprocessing standardizes the image representation before landmark prediction. As summarized in Table~\ref{tab:top10-preprocessing}, all ten teams reported resizing and normalization, with input sizes ranging from $256\times256$ to $518\times518$. Most teams used inputs of $512\times512$ or $518\times518$, whereas T2 used $256\times256$. The reported methods generally resized the full image; T5 specifically used aspect-preserving letterboxing to $518\times518$, while T10 also letterboxed images to preserve their native aspect ratio. Output heatmap resolutions varied across teams: T4 and T9 used $128\times128$ heatmaps, and T8 used $96\times96$ heatmaps, other teams used $64\times64$ . 

Teams commonly used photometric augmentation, particularly brightness and contrast adjustment, gamma perturbation and noise addition, while geometric augmentation varied across submissions. Several teams combined geometric transforms such as rotation, scaling, translation or flipping with photometric changes; T6 reported photometric augmentation only. Other approaches included mosaic augmentation in T5 and split-screen augmentation in T3, which generated additional examples from B-mode/Doppler regions. T10 used shift, scale and rotation but excluded elastic deformation to preserve anatomical geometry. T4 also applied photometric transformations at inference, alongside its training augmentations. These shared patterns and team-specific choices are summarized in Table~\ref{tab:top10-preprocessing}.

\subsubsection{Architecture and Loss Functions}
All ten teams used pretrained encoders, drawing on DINOv2, DINOv3 or ultrasound-specific foundation models. DINOv2 variants were reported by T1, T5, T6, T7 and T10; DINOv3 variants by T3, T4 and T9; T2 used USFM and T8 used UltraFedFM. Across these backbones, task-specific prediction heads were the prevailing design, with most teams predicting landmark heatmaps. The implementations varied: T1 and T3 used a shared encoder with nine task-specific heads, T4 and T9 used task-specific heatmap heads, and T6 and T10 used heatmap heads with different configurations. T8 added an auxiliary segmentation head, whereas T2 combined its landmark decoder with reconstruction, latent-transition and geometry-projection branches. T5 and T7 used more elaborate coordinate-prediction designs. T5’s task-specific modules fed a three-stage readout for coarse localization, anatomical refinement and sub-patch adjustment. T7 combined DSNT, RLE and SimCC heads, including a dual RLE–SimCC formulation. Thus, the teams predominantly used task-specific heatmap prediction, while T5 and T7 incorporated structured coordinate-readout strategies (Table~\ref{tab:top10-architecture}).

The teams used heatmap- or coordinate-based objectives to supervise landmark localization, with additional terms reflecting their prediction architectures and task-specific outputs (Table~\ref{tab:top10-architecture}). T1 used DINO self-distillation cross-entropy during self-supervised pretraining, followed by sigmoid heatmap MSE during supervised fine-tuning. T2 reported masked-reconstruction, future-state prediction and geometry-anchoring losses for pretraining, and landmark heatmap $L_2$ loss for fine-tuning. Among the remaining teams, T3 and T4 used heatmap-based objectives: T3 reported weighted heatmap MSE, whereas T4 used Adaptive Wing loss for both labelled and pseudo-labelled samples. T6 and T10 combined heatmap MSE with coordinate regression, using Smooth-$L_1$ and MSE coordinate losses, respectively. Several teams augmented these localization objectives with losses for related measurements or anatomical structure. T5 combined landmark and heatmap losses with clinical-measurement, confidence, derived-box, supportive-geometry, anatomy-constraint, sign and shape-consistency terms. T9 paired heatmap and coordinate losses with measurement-consistency and task-specific geometric losses. T8 combined Adaptive Wing and clinical-parameter losses with binary cross-entropy and Dice losses for its auxiliary segmentation head. T7 used objectives matched to its prediction heads: coordinate Smooth-$L_1$ and Jensen--Shannon regularization for DSNT, residual negative log-likelihood for RLE, Gaussian soft-label cross-entropy with coordinate Smooth-$L_1$ for SimCC, and a branch-agreement loss for the dual RLE--SimCC head. For semi-supervised training, teams added objectives that used unlabeled images through pseudo-labels or teacher--student consistency. T4 applied its heatmap loss to pseudo-labelled samples and included distillation and adapter-regularization losses in the FA-specific stage. T5 used pseudo-label distillation, warped-view anatomy and confidence-related terms within its Mean Teacher framework. T6 and T10 used confidence-masked MSE consistency between teacher and student heatmaps, whereas T8 used teacher--student feature consistency, domain-balanced consistency and landmark-aware world-modelling losses.

\subsubsection{Post-processing and Model Ensembling}
Post-processing and prediction aggregation varied from single-model decoding to multi-checkpoint ensembles (Table~\ref{tab:top10-preprocessing}). T1, T3, T4, T6 and T7 ensembled predictions, but differed in their fusion and decoding strategies: T1 combined three-scale predictions across seven checkpoints and applied task-specific geometric corrections; T3 averaged normalized heatmaps before vote-based decoding and landmark-pair corrections; T4 averaged heatmaps across five checkpoints and photometric views before DARK decoding; T6 combined four checkpoints across five rotational views and decoded the averaged heatmaps with DARK; and T7 hierarchically aggregated 17 checkpoints across three blocks, including multiscale inference. T5 used rotational TTA and ellipse-consensus processing for HC and FA without ensembling separately trained models. By contrast, T2, T8, T9 and T10 used single-model inference: T2 decoded heatmaps by argmax, T8 extracted landmark peaks and calculated clinical parameters, T9 reported no additional post-processing, and T10 used DSNT to obtain sub-pixel coordinates.(Table~\ref{tab:top10-preprocessing}).

\subsubsection{Specification of the Learning Process}
The teams adopted different strategies for combining supervised, self-supervised and semi-supervised learning (Table~\ref{tab:top10-architecture}). T1 first pretrained its encoder using DINO self-distillation on the challenge's unlabeled images, then fine-tuned the encoder and task-specific heatmap heads using labelled data. T2 similarly reported a pretraining--fine-tuning sequence, using masked reconstruction, future-state prediction and geometry anchoring before training its landmark heatmap decoder. T3 trained supervised models and then applied iterative pseudo-labelling, whereas T4 combined supervised training with pseudo-label fine-tuning and a final FA-specific adapter stage. T5 used a staged supervised-to-semi-supervised training procedure with a Mean Teacher framework. T6 first trained on labelled data with DSNT coordinate regularization and then applied Mean Teacher learning to approximately 191,000 unlabeled images. T8 also followed supervised training with Mean Teacher semi-supervised learning. By contrast, T7 and T9 reported supervised training without a semi-supervised stage. T10 used supervised and consistency objectives within a Mean Teacher framework.

All teams used pretrained encoders and reported AdamW as the optimizer, but the encoder sources and use of external data differed. T1, T5, T6, T7 and T10 used DINOv2 variants; T3, T4 and T9 used DINOv3-based encoders; T2 used USFM; and T8 used UltraFedFM. T1 used the external FMB dataset for HC calibration, whereas T8 reported using ten external datasets, including datasets with segmentation labels for auxiliary supervision.
\begin{figure}[!htbp]
\centering
\includegraphics{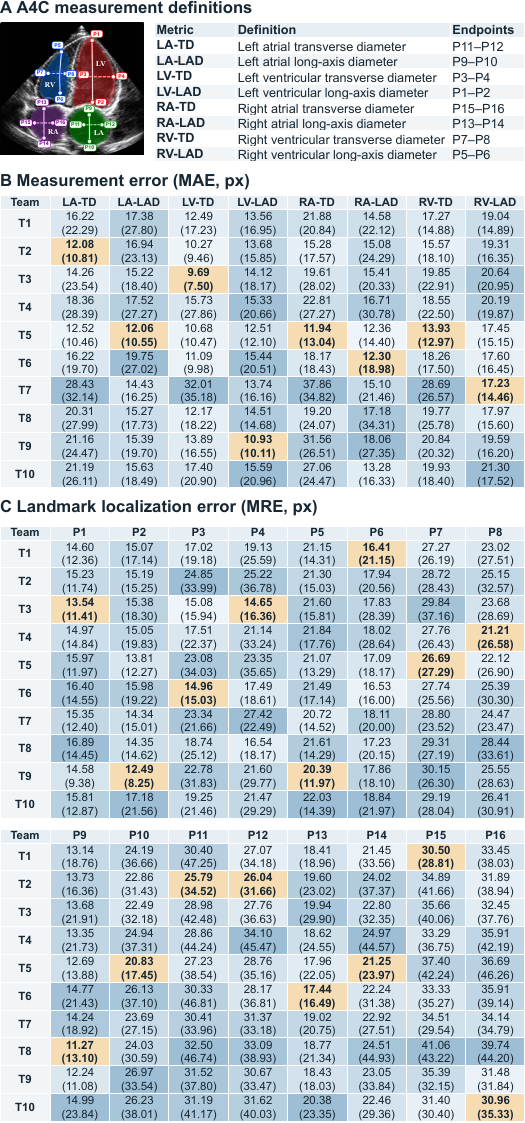}
\caption{\textbf{Cardiac chamber measurements and landmark localization in apical four-chamber (A4C) echocardiography.}
  \textbf{(A)} A4C measurement definitions.  \textbf{(B)} Mean absolute error and \textbf{(C)} Mean radial error.}
\label{Figure1}
\end{figure}
Data partitioning and checkpoint selection also varied. T1 used group-aware five-fold cross-validation with task-uniform sampling, while T3 used grouped folds and selected checkpoints based on validation localization error. T4 trained five fold-specific models. T5 did not use cross-validation: it held out a local validation split during supervised training and the first semi-supervised round, then included those images in the training set for the final round. T6 likewise used a local validation split rather than cross-validation. T8 selected its semi-supervised student based on validation performance. 

\begin{figure}[!htbp]
\centering
\includegraphics{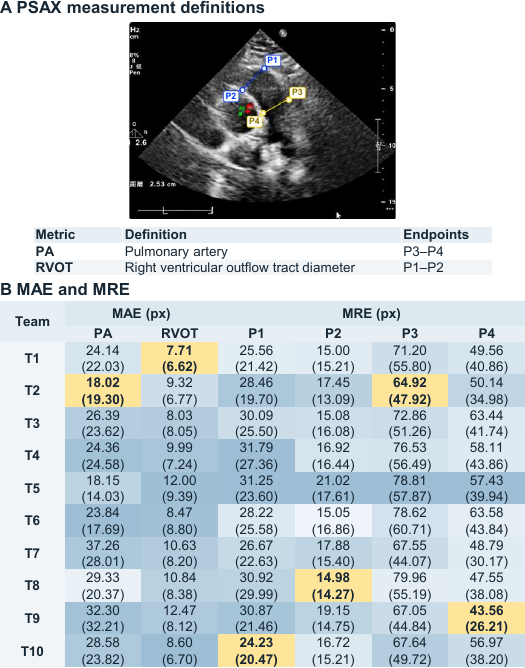}
\caption{\textbf{Pulmonary artery and right ventricular outflow tract measurements and landmark localization in parasternal short-axis (PSAX) echocardiography.}
  \textbf{(A)} PSAX measurement definitions.
  \textbf{(B)} Mean absolute error and Mean radial error.}
\label{Figure2}
\end{figure}

\section{Results}
In this section, we summarize the performance of the top 10 teams across the nine FoundUS tasks and present their ranking results. In Section 5.1, We quantitatively evaluate the point detection and parameter measurement results of the 10 methods on each task, respectively. In Section 5.2, we analyze the team rankings for each task and their overall rankings across the challenge, along with the stability of these rankings.
\subsection{Quantitative Results}
\begin{figure}[!htbp]
\centering
\includegraphics{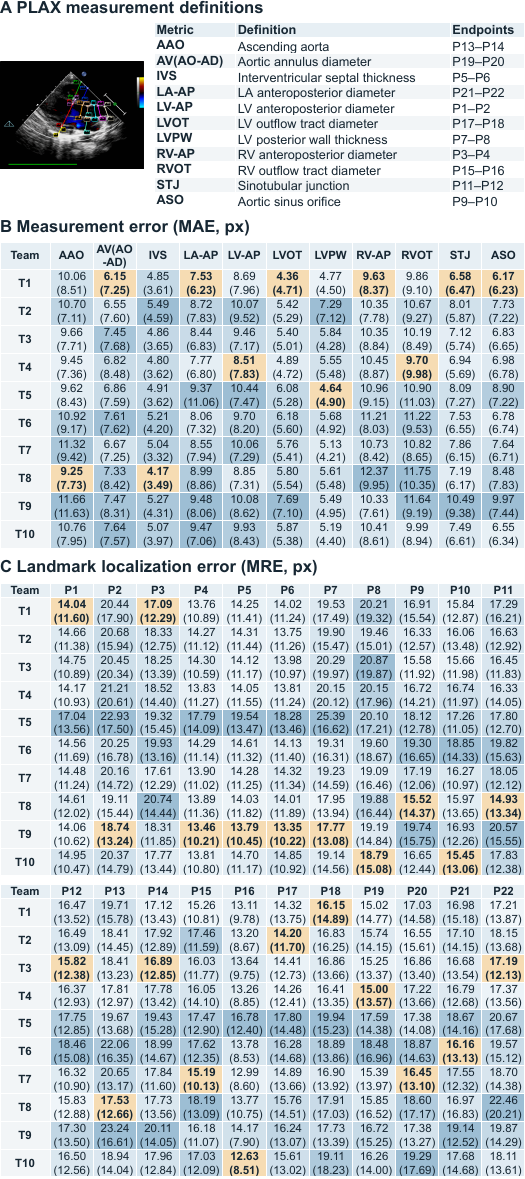}
\caption{\textbf{Cardiac measurements and landmark localization in
  parasternal long-axis (PLAX) echocardiography.}
  \textbf{(A)} PLAX measurement definitions and their landmark endpoints.
  \textbf{(B)} Mean absolute error (MAE) for the 11 measurements.
  \textbf{(C)} Mean radial error (MRE) for the 22 landmarks.
  Errors are reported in pixels.}
\label{Figure3}
\end{figure}
We evaluate the 10 methods across two scenarios: cardiac ultrasound and obstetric ultrasound. The cardiac ultrasound scenario comprises four tasks (A4C, PLAX, PSAX, and IVC), with 44 landmarks and 22 measurement parameters in total. The obstetric ultrasound scenario comprises five tasks (AOP, HC, FA, CL, and FF), with 16 landmarks and seven measurement parameters in total. We quantify landmark detection and parameter measurement performance using the mean radial error (MRE) and mean absolute error (MAE), respectively.

\subsubsection{A4C Measurement and Localization}
\begin{figure}[!htbp]
\centering
\includegraphics{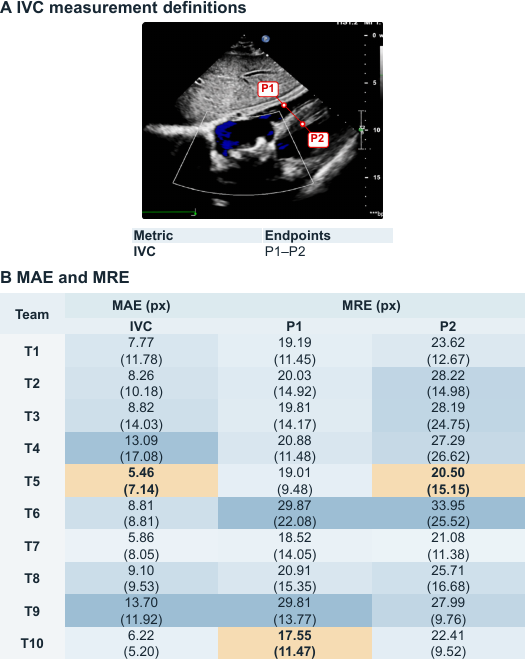}
\caption{\textbf{Inferior vena cava (IVC) diameter measurement and
  landmark localization on ultrasound.}
  \textbf{(A)} Definition of the IVC diameter using landmarks P1 and P2
  as endpoints.
  \textbf{(B)} Mean absolute error (MAE) for the IVC diameter and mean
  radial error (MRE) for each endpoint across the ten teams.
  Errors are reported in pixels.}
\label{Figure4}
\end{figure}
Figure~\ref{Figure1} presents the measurement definitions and quantitative results for the A4C task. As shown in Figure~\ref{Figure1}A, eight cardiac parameters are derived from 16 anatomical landmarks: left atrial transverse and long-axis diameters (LA-TD, P11--P12; LA-LAD, P9--P10), left ventricular transverse and long-axis diameters (LV-TD, P3--P4; LV-LAD, P1--P2), right atrial transverse and long-axis diameters (RA-TD, P15--P16; RA-LAD, P13--P14), and right ventricular transverse and long-axis diameters (RV-TD, P7--P8; RV-LAD, P5--P6). Figure~\ref{Figure1}B shows MAE for the 10 teams across the eight measurement parameters. T5 achieved the lowest errors for LA-LAD, RA-TD, and RV-TD. T3 obtained the lowest MAE for LV-TD, T9 for LV-LAD, T6 for RA-LAD, and T7 for RV-LAD. Among the eight parameters, RA-TD and RV-LAD generally showed higher errors across teams. Figure~\ref{Figure1}C summarizes landmark localization performance using MRE. The lowest MRE was achieved by different teams across landmarks. Localization errors were generally higher for P11--P12 and P15--P16 than for several other landmarks.

The relationship between measurement accuracy and landmark localization performance varied across parameters. In particular, T5 achieved the lowest MAE for RA-TD and RV-TD, whose endpoint landmarks also had relatively low MREs for T5. However, this correspondence was not consistent across all parameters: for example, T9 achieved the lowest MAE for LV-LAD, although its MREs for P1 and P2 were not the lowest among teams. 
\begin{figure}[!htbp]
\centering
\includegraphics{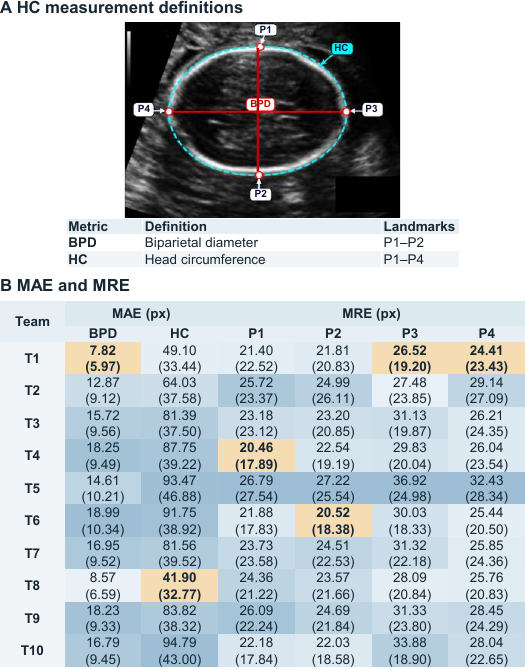}
\caption{\textbf{Fetal head biometry and landmark localization on ultrasound.}
  \textbf{(A)} The biparietal diameter (BPD) is measured between P3 and P4,
  and the head circumference (HC) is represented by a dashed ellipse
  through landmarks P1--P4.
  \textbf{(B)} Mean absolute error (MAE) for BPD and HC and mean radial
  error (MRE) for the four landmarks across ten teams.
  Errors are reported in pixels.}
\label{Figure5}
\end{figure}
\subsubsection{PSAX Measurement and Localization}

Figure~\ref{Figure2} presents the measurement definitions and quantitative results for the PSAX task. As shown in Figure~\ref{Figure2}A, two measurements are defined using four anatomical landmarks: pulmonary artery diameter (PA), measured between P1 and P2, and right ventricular outflow tract diameter (RVOT), measured between P3 and P4. Figure~\ref{Figure2}B shows the MAE for the 10 teams across the two measurements. T2 achieved the lowest MAE for PA, while T1 performed best for RVOT. Landmark localization performance, evaluated using MRE, varied across landmarks: T10 achieved the lowest MRE for P1, T8 for P2, and T9 for both P3 and P4. Across teams, MREs were substantially higher for P3 and P4 than for P1 and P2.

\begin{figure}[!htbp]
\centering
\includegraphics{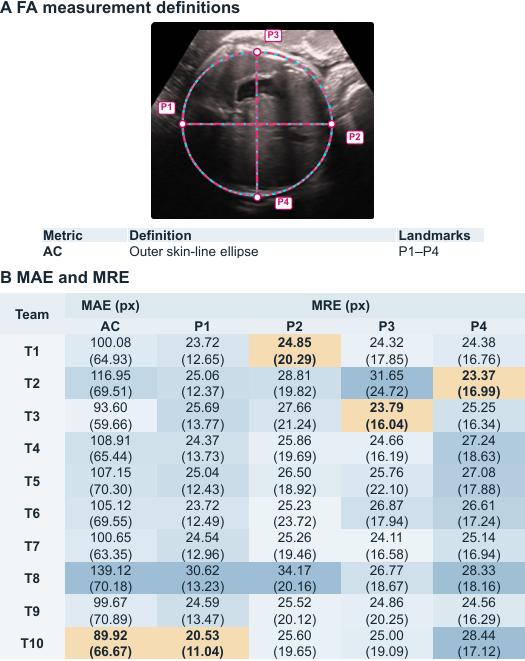}
\caption{\textbf{Fetal abdominal circumference measurement and landmark
  localization on ultrasound.}
  \textbf{(A)} Abdominal circumference (AC) is measured along an ellipse
  tracing the outer skin line of the fetal abdomen through landmarks P1--P4.
  \textbf{(B)} Mean absolute error (MAE) for AC and mean radial error (MRE)
  for each of the four landmarks across ten teams.
  Both errors are reported in pixels.}
\label{Figure9}
\end{figure}

\subsubsection{PLAX Measurement and Localization}

Figure~\ref{Figure3} presents the measurement definitions and quantitative results for the PLAX task. As shown in Figure~\ref{Figure3}A, 11 measurements are derived from 22 anatomical landmarks: ascending aorta (AAO, P13--P14), aortic annulus diameter (AV(AO-AD), P19--P20), interventricular septal thickness (IVS, P5--P6), left atrial anteroposterior diameter (LA-AP, P21--P22), left ventricular anteroposterior diameter (LV-AP, P1--P2), left ventricular outflow tract diameter (LVOT, P17--P18), left ventricular posterior wall thickness (LVPW, P7--P8), right ventricular anteroposterior diameter (RV-AP, P3--P4), right ventricular outflow tract diameter (RVOT, P15--P16), sinotubular junction (STJ, P11--P12), and aortic sinus orifice (ASO, P9--P10). Figure~\ref{Figure3}B shows the MAE for the 10 teams across the 11 measurement parameters. T8 achieved the lowest MAE for AAO and IVS. T1 performed best for AV(AO-AD), LA-AP, LVOT, RV-AP, RVOT, and STJ, while T5 achieved the lowest MAE for LV-AP and LVPW. T3 obtained the lowest MAE for ASO. Figure~\ref{Figure3}C summarizes landmark localization performance using MRE. The team with the lowest MRE varied across landmarks: T1 performed best for P1, P3, P13, and P16; T8 for P2, P7, P11, and P22; T9 for P4--P6; T10 for P8, P10, P14, P19, and P20; T7 for P9, P15, and P18; T2 for P12; and T4 for P17 and P21. Localization errors were generally higher for P2, P7--P8, P13--P14, P18, and P22 than for several other landmarks.

\subsubsection{IVC Measurement and Localization}
Figure~\ref{Figure4} presents the measurement definition and quantitative results for the IVC task. As shown in Figure~\ref{Figure4}A, IVC is measured as the distance between two anatomical landmarks, P1 and P2. Figure~\ref{Figure4}B shows the MAE for IVC measurement and the MRE for the two landmarks across the 10 teams. T5 achieved the lowest MAE for IVC and the lowest MRE for P2, whereas T10 obtained the lowest MRE for P1. Across teams, localization errors were generally higher for P2 than for P1.
\begin{figure}[!htbp]
\centering
\includegraphics{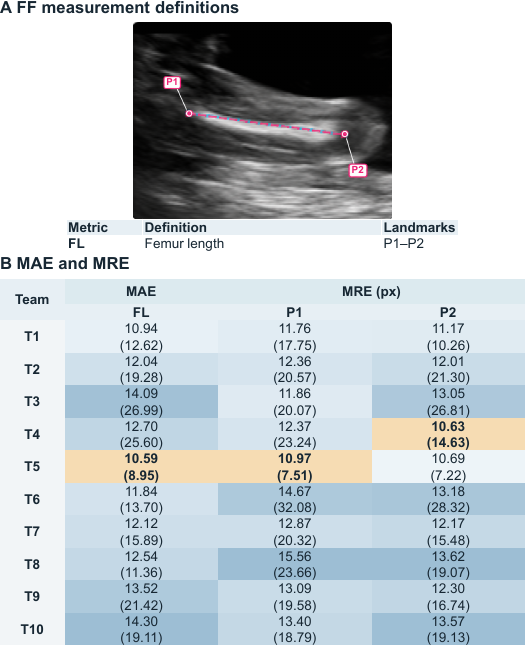}
\caption{\textbf{Fetal femur length measurement and landmark localization
  on ultrasound.}
  \textbf{(A)} Femur length (FL) is defined as the distance between
  landmarks P1 and P2.
  \textbf{(B)} Mean absolute error (MAE) for femur length and mean radial
  error (MRE, in pixels) for each landmark across ten teams.}
\label{Figure6}
\end{figure}

\subsubsection{HC Measurement and Localization}
Figure~\ref{Figure5} presents the measurement definitions and quantitative results for the HC task. As shown in Figure~\ref{Figure5}A, biparietal diameter (BPD) is measured as the distance between P3 and P4, whereas head circumference (HC) is calculated from an ellipse defined by landmarks P1--P4. Figure~\ref{Figure5}B shows the MAE for BPD and HC and the MRE for the four landmarks across the 10 teams. T1 achieved the lowest MAE for BPD, while T8 obtained the lowest MAE for HC. For landmark localization, T4 achieved the lowest MRE for P1, T6 for P2, and T1 for both P3 and P4. Across teams, HC measurement errors were higher than BPD errors, and localization errors were generally higher for P3 and P4 than for P1 and P2. Overall, T1 performed best for BPD measurement and for localizing its corresponding endpoints, P3 and P4.

\begin{figure}[!htbp]
\centering
\includegraphics{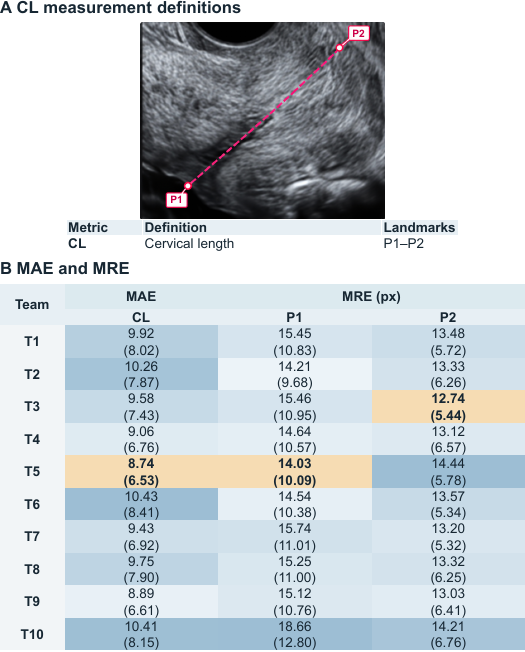}
\caption{\textbf{Cervical length measurement and landmark localization on
  ultrasound.}
  \textbf{(A)} Cervical length (CL) is defined as the distance between
  landmarks P1 and P2.
  \textbf{(B)} Mean absolute error (MAE) for cervical length and mean
  radial error (MRE, in pixels) for each landmark across ten teams.}
\label{Figure7}
\end{figure}
\subsubsection{FA Measurement and Localization}

Figure~\ref{Figure9} presents the measurement definition and quantitative results for the FA task. As shown in Figure~\ref{Figure9}A, abdominal circumference (AC) is measured along an outer skin-line ellipse defined by four landmarks (P1--P4). Figure~\ref{Figure9}B reports the MAE for AC and the MRE for each landmark across the 10 teams. T10 achieved the lowest MAE for AC and the lowest MRE for P1. For the remaining landmarks, T1, T3, and T2 achieved the lowest MREs for P2, P3, and P4, respectively. Landmark localization errors were broadly similar across teams, although errors for P2 were generally higher than those for P1.

\subsubsection{FF Measurement and Localization}

Figure~\ref{Figure6} presents the measurement definition and quantitative results for the FF task. As shown in Figure~\ref{Figure6}A, femur length (FL) is measured as the distance between two anatomical landmarks, P1 and P2. Figure~\ref{Figure6}B reports the MAE for FL and the MRE for both landmarks across the 10 teams. T5 achieved the lowest MAE for FL and the lowest MRE for P1, while T4 obtained the lowest MRE for P2. Localization errors were broadly comparable between the two landmarks across teams. 

\begin{figure}[!htbp]
\centering
\includegraphics{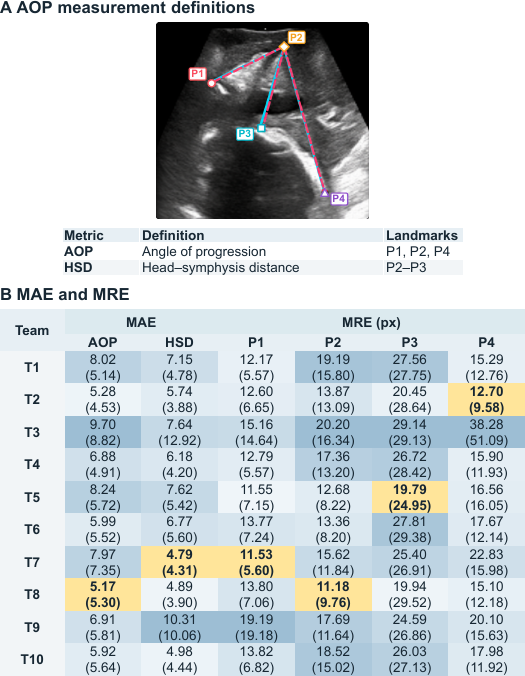}
\caption{\textbf{Angle of progression, head--symphysis distance, and
  landmark localization on ultrasound.}
  \textbf{(A)} The angle of progression (AOP) is defined by P1, P2,
  and P4, with P2 as the vertex. The head--symphysis distance (HSD)
  is measured between P2 and P3.
  \textbf{(B)} Mean absolute error (MAE) for AOP and HSD and mean
  radial error (MRE, in pixels) for each of the four landmarks
  across ten teams.}
\label{Figure8}
\end{figure}

\subsubsection{CL Measurement and Localization}

Figure~\ref{Figure7} presents the measurement definition and quantitative results for the CL task. As shown in Figure~\ref{Figure7}A, cervical length (CL) is measured as the distance between two anatomical landmarks, P1 and P2. Figure~\ref{Figure7}B reports the MAE for CL and the MRE for both landmarks across the 10 teams. T5 achieved the lowest MAE for CL and the lowest MRE for P1, while T3 obtained the lowest MRE for P2. Across teams, localization errors were generally higher for P1 than for P2.

\begin{figure*}[!htbp]
\centering
\includegraphics[width=0.75\linewidth]{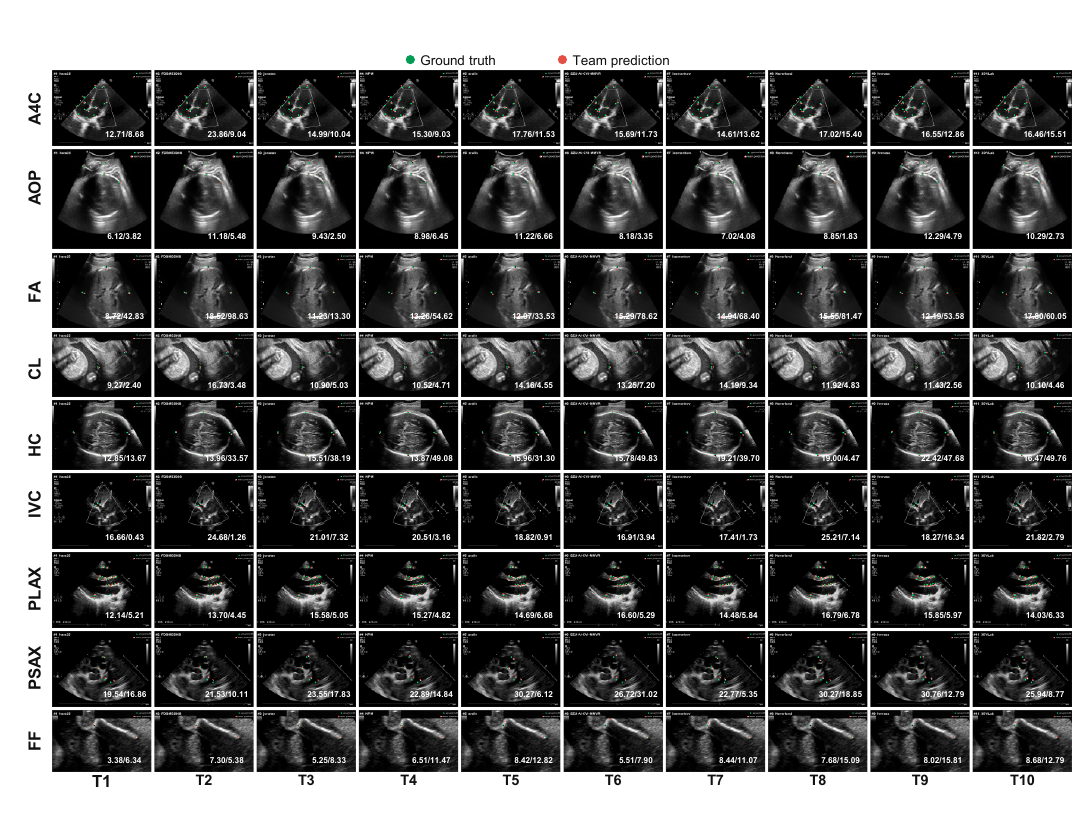}
\caption{\textbf{Visual comparison of landmark predictions across nine
  ultrasound tasks.}
  Each row shows the same ultrasound image for a given task, and each
  column corresponds to one of the ten teams (T1--T10).
  Green markers indicate ground-truth landmarks, and red markers
  indicate team predictions.}
\label{Figure13}
\end{figure*}

\begin{table*}[t]
\centering
\caption{Top 10 teams across nine tasks and their overall scores. Lower values indicate better performance.}
\label{tab:top10_task_metrics}
\resizebox{\textwidth}{!}{%
\begin{tabular}{l*{23}{c}}
\toprule
& \multicolumn{2}{c}{A4C}
& \multicolumn{2}{c}{AOP}
& \multicolumn{2}{c}{FA}
& \multicolumn{2}{c}{CL}
& \multicolumn{2}{c}{HC}
& \multicolumn{2}{c}{IVC}
& \multicolumn{2}{c}{PLAX}
& \multicolumn{2}{c}{PSAX}
& \multicolumn{2}{c}{FF}
& \multicolumn{2}{c}{Overall}
& \multicolumn{3}{c}{Scores} \\
\cmidrule(lr){2-3}
\cmidrule(lr){4-5}
\cmidrule(lr){6-7}
\cmidrule(lr){8-9}
\cmidrule(lr){10-11}
\cmidrule(lr){12-13}
\cmidrule(lr){14-15}
\cmidrule(lr){16-17}
\cmidrule(lr){18-19}
\cmidrule(lr){20-21}
\cmidrule(lr){22-24}
& MRE & MAE & MRE & MAE & MRE & MAE & MRE & MAE
& MRE & MAE & MRE & MAE & MRE & MAE & MRE & MAE
& MRE & MAE & MRE & MAE
& MRE Score & MAE Score & Final Score \\
\midrule
T1   & \textbf{22.017} & 16.555 & 18.553 & 7.583 & \textbf{24.318} & 100.075 & 14.467 & 9.925 & \textbf{23.536} & 28.463 & 21.406 & 7.773 & \textbf{16.443} & \textbf{7.150} & 40.327 & 15.922 & 11.463 & 10.939 & \textbf{21.392} & \textbf{22.709} & \textbf{0.07826} & \textbf{0.13071} & \textbf{0.10448} \\
T2   & 23.276 & 14.777 & \textbf{14.905} & 5.511 & 27.225 & 116.952 & \textbf{13.767} & 10.257 & 26.832 & 38.450 & 24.122 & 8.256 & 16.655 & 8.272 & 40.241 & \textbf{13.671} & 12.185 & 12.041 & 22.134 & 25.354 & 0.16057 & 0.20107 & 0.18082 \\
T3   & 22.209 & 16.098 & 25.693 & 8.671 & 25.597 & 93.596 & 14.097 & 9.579 & 25.931 & 48.558 & 24.002 & 8.819 & 16.488 & 7.781 & 45.365 & 17.210 & 12.451 & 14.085 & 23.537 & 24.933 & 0.19067 & 0.24676 & 0.21872 \\
T4   & 23.222 & 18.150 & 18.196 & 6.531 & 25.530 & 108.906 & 13.880 & 9.059 & 24.715 & 53.002 & 24.082 & 13.094 & 16.545 & 7.442 & 45.835 & 17.177 & 11.501 & 12.700 & 22.612 & 27.340 & 0.16657 & 0.27289 & 0.21973 \\
T5   & 22.875 & \textbf{12.931} & 15.146 & 7.928 & 26.097 & 107.155 & 14.235 & \textbf{8.735} & 30.839 & 54.041 & \textbf{19.754} & \textbf{5.460} & 18.942 & 8.252 & 47.127 & 15.073 & \textbf{10.829} & \textbf{10.594} & 22.872 & 25.574 & 0.31172 & 0.17617 & 0.24395 \\
T6   & 22.770 & 16.104 & 18.154 & 6.376 & 25.607 & 105.119 & 14.060 & 10.427 & 24.468 & 55.371 & 31.911 & 8.808 & 17.901 & 8.191 & 46.369 & 16.155 & 13.924 & 11.836 & 23.907 & 26.487 & 0.24564 & 0.27178 & 0.25871 \\
T7   & 23.928 & 23.437 & 18.845 & 6.379 & 24.763 & 100.650 & 14.470 & 9.426 & 26.352 & 49.256 & 19.800 & 5.857 & 16.702 & 8.143 & 40.224 & 23.947 & 12.518 & 12.117 & 21.956 & 26.579 & 0.14651 & 0.37838 & 0.26245 \\
T8   & 24.256 & 17.048 & 15.004 & \textbf{5.030} & 29.974 & 139.115 & 14.288 & 9.753 & 25.446 & \textbf{25.236} & 23.313 & 9.101 & 16.875 & 8.164 & 43.351 & 20.084 & 14.587 & 12.539 & 23.010 & 27.341 & 0.27347 & 0.27959 & 0.27653 \\
T9   & 23.448 & 18.929 & 20.393 & 8.614 & 24.882 & 99.675 & 14.072 & 8.888 & 27.640 & 51.026 & 28.899 & 13.701 & 17.454 & 9.052 & \textbf{40.158} & 22.382 & 12.698 & 13.523 & 23.294 & 27.310 & 0.18377 & 0.37603 & 0.27990 \\
T10  & 23.713 & 18.920 & 19.088 & 5.452 & 24.889 & \textbf{89.916} & 16.434 & 10.412 & 26.532 & 55.794 & 19.979 & 6.222 & 16.975 & 8.034 & 41.391 & 18.591 & 13.482 & 14.298 & 22.498 & 25.293 & 0.23827 & 0.32160 & 0.27993 \\
\bottomrule
\end{tabular}%
}
\end{table*}

\subsubsection{AOP Measurement and Localization}

Figure~\ref{Figure8} presents the measurement definitions and quantitative results for the AOP task. As shown in Figure~\ref{Figure8}A, this task includes two parameters: angle of progression (AOP), an angular measurement defined by landmarks P1, P2, and P4, and head--symphysis distance (HSD), a linear measurement between P2 and P3. Thus, unlike the linear distance and circumference measurements in the preceding tasks, AOP is an angle-based parameter. Figure~\ref{Figure8}B reports the MAE for AOP and HSD and the MRE for the four landmarks across the 10 teams. T8 achieved the lowest MAE for AOP, while T7 performed best for HSD. For landmark localization, T5 achieved the lowest MREs for P1 and P3, T8 for P2, and T2 for P4. Localization errors varied across landmarks, with P3 generally showing higher errors than P1 and P2.

\subsection{Qualitative Results}

Figure~\ref{Figure13} provides a qualitative comparison of landmark predictions from the 10 teams across the nine ultrasound tasks. Each image is annotated with MAE/MRE, allowing the quantitative errors to be considered alongside the visual alignment between predicted and ground-truth landmarks. The degree of alignment varies across teams and tasks, reflecting task-dependent differences in prediction accuracy. Across the nine tasks, T1 achieved the lowest MAE in all tasks. For MRE, T1 performed best in A4C, CL, and IVC, while T8 achieved the lowest error in AOP and HC, T3 in FA, T2 in PLAX and FF, and T7 in PSAX. Taken together, these results indicate that T1 showed the strongest overall performance across tasks, particularly in measurement accuracy, although the team with the best landmark localization varied by task.

\subsection{Ranking Results}
With MRE and MAE assigned equal weights of 0.5, the task-level results showed different leading teams across tasks (Table~\ref{tab:top10_task_metrics}). T5 achieved the best scores in A4C, FF and IVC; T8 in AOP; T10 in FA; T1 in HC and PLAX; T2 in PSAX; and T9 in CL. The results for all teams across the individual tasks and overall metrics are reported in Table~\ref{tab:top10_task_metrics}. Overall, T1 attained the lowest average MRE (21.392) and MAE (22.709), together with the lowest MRE score (0.07826), MAE score (0.13071) and final score (0.10448), and thus ranked first in the challenge.

To assess the robustness of the ranking method to the relative weighting of MRE and MAE, we examined how team ranks changed as the MAE weight varied from 0\% to 100\%, with the MRE weight set to \(1-w_{\mathrm{MAE}}\) (Fig.~\ref{fig:ranking_sensitivity}). The 50:50 weighting served as the baseline. T1 was fully invariant across the weighting range, remaining ranked first, indicating that its leading position was robust to changes in the relative metric weights. In contrast, the other teams showed varying degrees of rank sensitivity. T2 had low sensitivity, with a rank span of 1; T3, T4, T6, T8 and T10 had moderate sensitivity, with spans of 3; and T5, T7 and T9 had high sensitivity, with spans of 8, 8 and 5, respectively. Thus, although several teams changed position as the metric weights shifted, T1 remained the top-ranked team throughout the sensitivity analysis.

\begin{figure}[!htbp]
\centering
\includegraphics{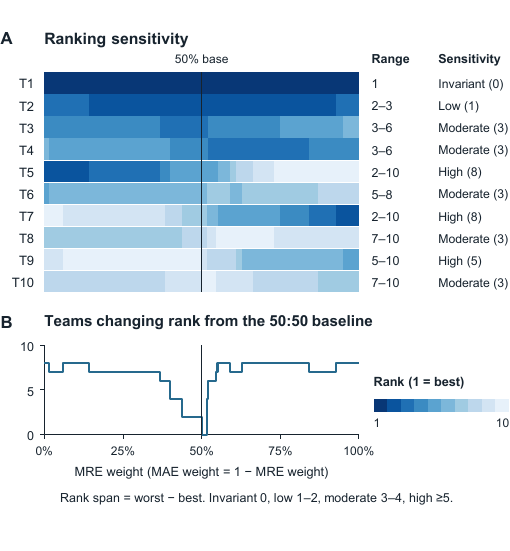}
\caption{\textbf{Sensitivity of team rankings to the relative weights of
  MAE and MRE.}
  \textbf{(A)} Heatmap of ranks for T1--T10 as the mean
  absolute error (MAE) weight varies from 0\% to 100\%, with the mean
  radial error (MRE) weight set to the remainder. Rank 1 is best.
  The right columns show each team's rank range and sensitivity category,
  based on the difference between its worst and best ranks.
  \textbf{(B)} Number of teams whose rank differs from the 50:50 baseline
  at each MAE weight. The solid line marks the equal-weight baseline,
  and the dashed line marks the 25\% MAE reference.}
\label{Figure14}
\end{figure}

\section{Discussion}
Ultrasound biometry converts anatomical images into quantitative measurements that inform prenatal screening, intrapartum monitoring and cardiac assessment. Its clinical value depends on the reproducibility of measurements across imaging views, anatomical structures and acquisition settings. However, most automated methods have been developed for specific applications, leaving open the question of whether a single model can reliably localise landmarks and derive measurements across diverse ultrasound domains. FoundUS was established to address this gap by providing a shared challenge and evaluation framework. In this study, we analysed methods submitted to FoundUS, focusing on landmark localisation and measurement across nine tasks. The results demonstrate the potential of foundation models and semi-supervised learning for ultrasound biometry, while also showing that their benefits vary across tasks and domains. The main findings are as follows: (1) Although no single team led every task, T1 achieved the strongest overall performance. (2) Measurement accuracy varied by task and by the geometry used to derive each parameter. Errors were relatively low for cervical length, femur length, angle of progression and inferior vena cava diameter, but substantially higher for head and abdominal circumference. (3) Task-specific external data can improve performance on the corresponding task, while incorporating prior knowledge and using a coarse-to-fine, multistage strategy can further enhance accuracy. (4) The leading solutions highlight the promise of foundation models and semi-supervised learning, although their benefits were not consistent across tasks and domains. Overall, variation in performance and the amplification of landmark errors in some derived measurements underscore the need for further research on cross-domain generalisation and measurement reliability, as well as clinical validation, before these methods can be widely deployed.

\subsection{Unique Contributions of FoundUS}
Unlike ultrasound benchmarks developed for a single organ or clinical application, FoundUS evaluates whether a unified approach can support landmark localisation and measurement across nine tasks spanning prenatal, intrapartum and adult cardiac ultrasound. The benchmark includes 60 landmarks and 29 derived parameters, with 199,207 images acquired at four countries using 13 scanners. This shared framework enables comparison across different anatomical structures, imaging views and acquisition settings, addressing a central challenge in ultrasound biometry: whether methods can generalise beyond the task or domain on which they were developed.

The FoundUS challenge highlights the value of combining shared representations with task-specific adaptation for ultrasound biometry across diverse clinical domains. This is illustrated by the leading solutions, which addressed the distinct demands of landmark localisation and measurement using different strategies. T1 achieved the strongest overall performance, and its leading position remained stable when the relative weights assigned to localisation and measurement errors were varied. At the same time, task-level leaders differed, indicating that performance on one application did not necessarily predict performance across all nine tasks. \textcolor{red}{T1 illustrates how a shared representation can be adapted to heterogeneous tasks.} The team continued self-supervised DINOv2 ViT-B pretraining on 24,467 challenge-provided unlabelled images, updating only the final transformer blocks and layer normalisation. The resulting encoder was shared across nine task-specific heatmap heads, allowing the model to learn common ultrasound features while retaining separate prediction heads for each task. The final system combined seven checkpoints from three model families, with task-specific refinements for head circumference, and used five-fold, group-aware cross-validation to guide method selection. At inference, targeted geometric post-processing incorporated known landmark relationships for fetal and head circumference measurements; an externally fitted correction was applied only to out-of-domain head image sizes. Together, these choices offer a plausible explanation for T1’s strong and stable overall results: shared self-supervised features supported learning across tasks, while task-specific heads, ensemble predictions and anatomy-informed post-processing addressed differences in anatomy and measurement geometry.

A further distinctive contribution of the FoundUS benchmark lies in systematically demonstrating the critical role of geometric anatomical priors, auxiliary supervision and curated external resources for reliable ultrasound biometry, beyond generic foundation‑model feature extraction. While most participating teams relied purely on heatmap‑based landmark regression from shared visual backbones, top‑performing solutions gained substantial task‑specific improvements by explicitly encoding domain knowledge about measurement geometry, anatomical shapes and auxiliary anatomical representations. Team T5 incorporated PCA‑derived shape priors within its three‑stage GEO‑SHAPE‑FINE readout, enforcing biologically plausible landmark configurations derived from training annotations; this structured geometric constraint yielded competitive performance on ellipse‑based and linear biometric tasks without separate post‑hoc geometric correction. Meanwhile, Team T2 and Team T8 introduced auxiliary segmentation‑mask supervision as complementary learning signals: T2 leveraged temporal latent‑state modelling to capture inter‑frame relationships from cardiac ultrasound video sequences, which contributed to its leading performance on the parasternal long‑axis (PLAX) cardiac task, whereas T8 integrated multi‑source segmentation annotations from public ultrasound datasets to regularize landmark learning, securing the best result for the angle‑of‑progression (AOP) task. Complementing internal modelling modifications, selective usage of high‑quality external datasets drove notable task‑level gains: Team T1 calibrated its ellipse‑related head‑circumference (HC) post‑processing using an independent multi‑centre fetal‑head landmark dataset and obtained top HC measurement accuracy, and Team T8 harnessed publicly available obstetric ultrasound segmentation and landmark corpora to boost AOP performance. Other competing teams adopted alternative geometric remedies including ellipse‑consensus fitting, length‑preserving geometric projection, pair‑collapsing correction and multi‑view test‑time augmentation, delivering superior results for individual tasks even if they did not dominate across all nine biometry settings. \textcolor{red}{These observations have a clinical implication. General-purpose vision foundation encoders alone cannot compensate for missing measurement-specific anatomical geometry.} Superior biometric accuracy frequently depends on injecting task‑aware geometric constraints, auxiliary representation supervision or well‑curated external domain data. Simply scaling model capacity or unlabelled pre‑training data does not guarantee consistent, clinically usable biometric outputs across diverse ultrasound views.

\subsection{Coarse‑to‑Fine and Multi‑Stage Strategy}
The participating solutions adopted divergent multi‑stage training pipelines, while only three teams (T7, T9, T10) implemented fully end‑to‑end optimisation without intermediate pretraining or sequential fine‑tuning steps. Multi‑stage approaches can be broadly categorised into two‑stage and three‑stage paradigms, differing primarily in where coarse‑to‑fine refinement is instantiated within the overall workflow.

\begin{figure}[t]
\centering
\includegraphics{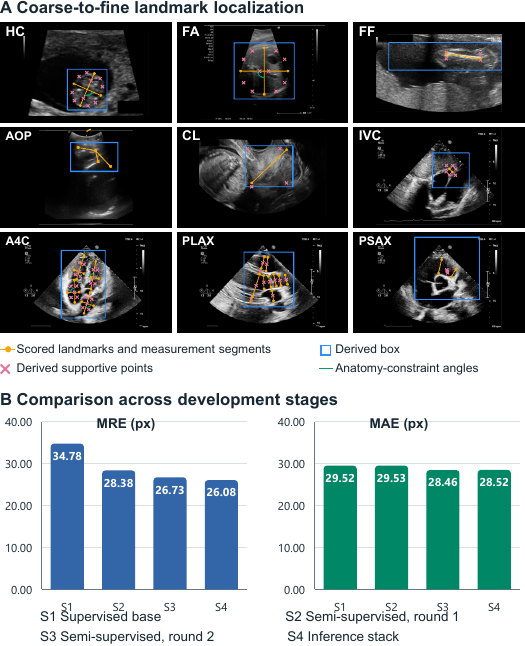}
\caption{\textbf{Coarse-to-fine landmark localization and performance
  across development stages.}
  \textbf{(A)} Representative images from nine ultrasound tasks showing
  scored landmarks and measurement segments (orange), derived support
  points (pink crosses), derived bounding boxes (blue), and angles used
  as anatomical constraints (green).
  \textbf{(B)} Mean radial error (MRE) for landmark localization and
  mean absolute error (MAE) for ultrasound measurements, both in pixels,
  across four development stages. S1 is the supervised baseline,
  S2 and S3 are the first and second rounds of semi-supervised training,
  and S4 is the inference stack.}
\label{Figure12}
\end{figure}

Two‑stage pipelines follow a shared high‑level blueprint: the first stage injects domain‑relevant prior knowledge using either self‑supervised learning, auxiliary supervision or pseudo‑labelling, and the second stage performs task‑specific fine‑tuning on annotated landmark data. Substantial performance differences across teams arise not from the two‑stage structure itself, but from the type of prior knowledge encoded in the initial phase. T1 adapted a publicly pre‑trained DINOv2 backbone to ultrasound imagery via DINO‑style self‑supervised distillation on deduplicated in‑competition unlabelled data, followed by joint fine‑tuning of the shared encoder and task‑specific heatmap heads; this appearance‑oriented domain adaptation yielded state‑of‑the‑art results for the HC and PLAX tasks. T2 incorporated temporal and geometric priors during its initial pretraining phase: the shared encoder was pre‑trained on unlabelled ultrasound video clips using complementary self‑supervised objectives including masked reconstruction, latent‑state transition prediction and geometry‑conditioned anchoring, before being coupled with a landmark heatmap decoder for supervised fine‑tuning, achieving top performance on the PSAX task. Instead of self‑supervised pre‑training, T8 exploited auxiliary segmentation annotations from external public datasets for multi‑task supervised learning in its first stage, and subsequently entered a mean‑teacher semi‑supervised phase equipped with dual‑domain consistency and landmark‑aware world‑modelling, which delivered leading AOP performance. T3 and T6 represented a resource‑constrained variant of the two‑stage framework: they performed standard supervised training, followed by iterative semi‑supervised refinement through pseudo‑labels generated exclusively from in‑competition unlabelled samples.

Three‑stage workflows further externalise coarse‑to‑fine refinement across training phases, combining supervised optimisation, progressive semi‑supervised self‑training and a dedicated inference‑level consensus stack. T5 provides a canonical instantiation of this philosophy, where coarse‑to‑fine reasoning is implemented at two nested levels: within the network readout head and across the full training lineage. Internally, a unified DINOv2‑based model processes all nine biometric tasks via a three‑branch GEO‑SHAPE‑FINE readout module. The GEO branch produces coarse landmark estimates through soft‑argmax over patch‑grid spatial memory; the SHAPE branch regularises landmark configurations using task‑specific PCA statistical‑shape bases derived from normalised training annotations, whose outputs are fused with GEO outputs at a fixed 0.5/0.5 weighting; the FINE branch then samples one‑dimensional feature profiles along measurement axes from high‑resolution feature maps to predict bounded sub‑pixel offsets. Notably, anatomical supportive points, bounding boxes and geometric constraints are differentiably derived from predicted landmarks instead of being explicitly predicted, forcing the model to optimise clinically meaningful anatomical configurations (Figure~\ref{Figure12}(A)). Across training stages, S1 corresponds to supervised baseline training optimised with composite losses integrating landmark coordinate terms, differentiable clinical‑parameter losses, heatmap cross‑entropy, confidence losses and anatomical regularisation. S2 introduces mean‑teacher semi‑supervised learning on the large in‑competition unlabelled corpus, applying confidence‑weighted pseudo‑label distillation and warped‑view anatomy consistency regularisation with linearly ramped objective weights. S3 continues semi‑supervised self‑training with expanded geometric augmentation ranges for small‑region anatomical structures. Finally, S4 constitutes the inference stack, which aggregates predictions from multiple rotated test‑time‑augmentation views, performs confidence‑driven task rerouting, and executes ellipse‑parameter consensus reconstruction for circumferential measurements including HC and FA. As quantified in Figure~\ref{Figure12}(B), the staged progression yields steady improvements in MRE: 34.78\,px (S1) $\rightarrow$ 28.38\,px (S2) $\rightarrow$ 26.73\,px (S3) $\rightarrow$ 26.08\,px (S4), while MAE for clinical parameters remains largely stable (29.52\,px $\rightarrow$ 29.53\,px $\rightarrow$ 28.46\,px $\rightarrow$ 28.52\,px). Benefiting from this nested coarse‑to‑fine design, T5 obtained the best test‑set performance on A4C, fetal femur (FF), and IVC tasks. T4 adopted an alternative three‑stage pipeline: initial supervised five‑fold cross‑validation training, semi‑supervised fine‑tuning on quality‑filtered offline pseudo‑labels generated from cross‑fold model consensus, and task‑specific lightweight adapter refinement exclusively for the FA task, where base model weights were frozen and only adapters were optimised alongside knowledge distillation and residual regularisation losses.

\subsection{Contributions of Prior Knowledge}
Beyond network architecture and multi‑stage training schedules, the FoundUS benchmark reveals that task‑specific geometric prior knowledge constitutes a critical, often under‑emphasized ingredient for accurate ultrasound biometry. The nine evaluation tasks fall into three fundamentally distinct geometric measurement categories defined by their landmark configurations: line‑segment measurements (e.g., FF, IVC, FA, CL) determined by two endpoints; angular measurements (AOP) formed by two intersecting lines anchored at three anatomical keypoints; and circumferential elliptical measurements (HC, FA) reconstructed from four landmarks that define the ellipse major and minor axes. Each measurement type imposes intrinsic anatomical and geometric constraints on valid landmark layouts, yet vanilla end‑to‑end heatmap regression optimizes only per‑point loss without explicitly encoding these structural relationships. Without appropriate priors, networks may produce locally plausible individual landmark coordinates that yield physically implausible, clinically invalid measurement configurations.
\begin{figure}[t]
\centering
\includegraphics{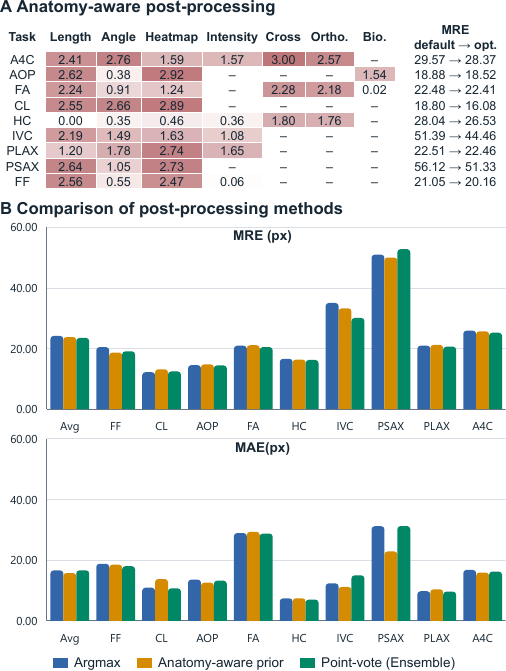}
\caption{\textbf{Anatomy-aware post-processing and comparison of
  post-processing methods across nine ultrasound tasks.}
  \textbf{(A)} Task-specific post-processing parameter values and mean
  radial error (MRE) under the default and optimized settings.
  \textbf{(B)} Comparison of Argmax, anatomy-aware prior, and point-vote
  ensemble using MRE for landmark localization and mean absolute error
  (MAE) for ultrasound measurements. Errors are reported in pixels.
  ``Avg'' denotes the average across the nine tasks.}
\label{Figure11}
\end{figure}
Participating teams materialized anatomical and geometric priors via two fundamentally distinct technical paradigms: constraints embedded within training‑time loss formulations or pretraining objectives, and lightweight heuristic priors exclusively enforced at inference‑time post‑processing. Representative of training‑integrated regularization, T5 incorporated PCA‑derived statistical‑shape bases within its GEO‑SHAPE‑FINE readout head alongside differentiable anatomical loss terms operating on derived supportive landmarks, bounding boxes, and angular anatomical constraints. This design embeds anatomical plausibility into model optimization rather than delegating correction entirely to post‑hoc inference‑stage adjustments. As quantified in Figure~\ref{Figure12}(B), multi‑stage progressive training yielded large reductions in landmark‑level mean radial error (MRE), while clinical‑parameter mean absolute error (MAE) remained comparatively stable. This dissociation of localization and measurement metrics delivers a key insight: improvements in raw landmark accuracy do not automatically translate to reliable biometric outputs unless compatible geometric priors are incorporated into the model pipeline. Other training‑time prior mechanisms yielded task‑specific performance gains: T2 injected inter‑frame temporal geometric consistency during pretraining through latent‑state transition prediction and geometry‑conditioned anchoring for ultrasound video sequences, exploiting cross‑frame anatomical continuity to achieve top‑ranked performance on the cardiac PSAX task. T8 adopted auxiliary segmentation‑derived priors sourced from public ultrasound datasets in its initial training phase; the rich dense anatomical context from these segmentation supervision signals enabled its leading performance for the AOP angular‑measurement task.

In contrast to training‑embedded regularisation, T3 ensemble demonstrates an alternative paradigm where all domain priors are deferred to inference‑time post‑processing, with no pairwise geometric regularisers present within the primary training objective. Built upon a DINOv3‑pretrained ConvNeXt‑Base backbone paired with independent task‑specific lightweight FPN heatmap heads, the baseline model optimizes standard per‑keypoint heatmap regression losses. All domain‑aware constraints are applied after network inference, acting on candidate landmark configurations sampled from predicted heatmaps. This suite of priors encompasses empirical measurement statistics from training annotations, geometric heuristics targeting length, angle, landmark orthogonality and cross‑measurement spatial relationships, as well as canonical landmark‑ordering conventions. Instead of manual heuristic weight tuning, an Optuna‑driven hyper‑parameter search optimizes the relative magnitude of each prior using leakage‑free out‑of‑fold validation partitions, yielding task‑adapted prior weighting coefficients visualized in Figure~\ref{Figure11}(A). Relative to naive argmax decoding, anatomy‑aware prior‑guided decoding delivered consistent aggregate performance gains: average MRE decreased from 24.17\,px to 23.80\,px and average MAE reduced from 16.60\,px to 15.74\,px. Improvements were especially pronounced for tasks susceptible to degenerate landmark outputs, including CL (MRE: $18.80 \to 16.08$\,px), IVC (MRE: $51.39 \to 44.46$\,px), and PSAX (MRE: $56.12 \to 51.33$\,px) (Figure~\ref{Figure11}(B)).

\begin{figure}[t]
\centering
\includegraphics{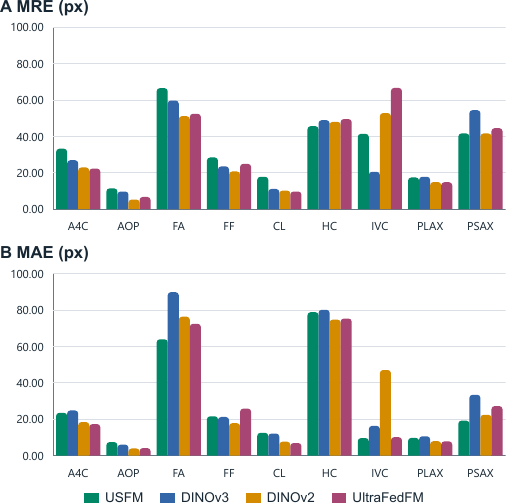}
\caption{\textbf{Comparison of four models across nine ultrasound tasks.}
  \textbf{(A)} Mean radial error (MRE) for landmark localization.
  \textbf{(B)} Mean absolute error (MAE) for ultrasound measurements.
  Both errors are reported in pixels. Within each task, the bars
  represent USFM, DINOv3, DINOv2, and UltraFedFM from left to right.}
\label{Figure10}
\end{figure}

\subsection{Contributions of Pretrained Models}
Pretrained visual encoders constituted the foundational building‑block for nearly all submitted solutions in the FoundUS challenge. Participating teams drew from two distinct families of publicly‑available foundation‑model weights: general‑purpose self‑supervised models pretrained on large‑scale natural‑image corpora (DINOv2 and DINOv3), and ultrasound‑specialized foundation models (USFM and UltraFedFM) pretrained on heterogeneous collections of medical ultrasound examinations. While natural‑image pretrained backbones offer powerful general visual feature representations, ultrasound‑oriented models are explicitly optimised to capture imaging artefacts, speckle patterns, tissue textures, and anatomical structures characteristic of ultrasound scans, potentially reducing the domain gap when transferred to downstream biometric tasks.

Among the top‑ranked submissions, T8 performed controlled ablation experiments under otherwise identical training pipelines to systematically benchmark DINOv2, DINOv3, USFM, and UltraFedFM, isolating the influence of encoder choice while keeping loss functions, semi‑supervised strategies, augmentation recipes, and head architectures fixed (Figure~\ref{Figure10}). Quantitative comparisons in Figure~\ref{Figure10} reveal that the ultrasound‑specific pretrained encoder UltraFedFM delivered the overall lowest mean radial error (MRE) and mean absolute error (MAE), outperforming USFM as well as both natural‑image‑origin DINO variants. The DINOv3 backbone yielded better overall landmark localisation than DINOv2 under this controlled setting, yet remained inferior to the two ultrasound‑pretrained models, demonstrating that improved natural‑image representation capacity does not straightforwardly translate to superior ultrasound biometry performance. Nevertheless, even natural‑image pretrained encoders (DINOv2 / DINOv3) proved highly competitive when paired with task‑tailored technical pipelines. Multiple teams (T1, T3, T4, T5, T6, T7, T9, T10) built high‑performing multi‑task ultrasound biometry systems upon DINO‑series weights, employing a rich diversity of complementary strategies including full‑encoder fine‑tuning or parameter‑efficient LoRA adaptation, task‑specialized heatmap‑based decoding heads, multi‑stage semi‑supervised mean‑teacher self‑training, geometric shape priors, ensemble aggregation, and anatomy‑aware inference‑time post‑processing. Benefiting from these downstream enhancements, these submissions secured task‑leading results across multiple evaluation tasks including A4C, FF, IVC, HC, PLAX, FA and CL.

\subsection{Failure Modes and Anatomical Challenges}
The FoundUS benchmark demonstrates that failure modes in generalist ultrasound biometry models are not randomly distributed across tasks, but are tightly coupled with anatomical complexity, sonographic visualisation conditions, and the spatial‑precision demands of each clinical measurement. Model performance tends to be more robust for tasks featuring large, visually distinct anatomical targets with clear tissue boundaries. By contrast, prediction reliability degrades substantially for scenarios involving crowded adjacent anatomical structures, convoluted tissue interfaces, small‑sized landmarks, low‑contrast soft tissues, or partially occluded anatomical boundaries. Such challenging conditions are intrinsic to clinical ultrasound: image appearance is heavily modulated by probe orientation, acoustic window quality, operator scanning technique, scanner hardware configurations and inter‑patient anatomical variation. Meanwhile, speckle noise, acoustic shadowing, reverberation artefacts, signal dropout and incomplete visualisation of target landmarks introduce further obstacles for accurate keypoint identification.

Qualitative inspection of model outputs further illustrates that aggregate global metrics such as overall MRE or MAE cannot fully characterise anatomically meaningful failure patterns. Solutions with comparable aggregate benchmark scores can exhibit qualitatively distinct error behaviours, including misplaced individual landmarks, implausible pairwise landmark distances, and invalid ellipse configurations for circumference measurements. These error patterns are especially consequential for multi‑landmark tasks such as cardiac four‑chamber views or fetal elliptical biometry, where models must capture not only the position of isolated anatomical points but also their mutual spatial relationships. Representative visual examples in Figure~\ref{Figure13} also reveal that samples which cause severe errors for one model may be predicted correctly by competing submissions. This observation indicates that prediction failure is not determined purely by raw image quality; it is additionally shaped by learned visual representations, embedded anatomical priors, and enforced geometric constraints.

Compared with pixel‑level segmentation tasks, landmark‑based regression for ultrasound biometry exhibits heightened sensitivity to subtle anatomical localisation errors. Segmentation outputs can tolerate moderate boundary shifts while retaining acceptable regional overlap metrics. However, landmark‑driven biometry demands high geometric fidelity for clinically defined anatomical endpoints and reference keypoints. Correctly identifying an anatomical region therefore does not guarantee that a model has captured its fine‑scale geometric layout. This limitation becomes especially prominent when landmarks are weakly demarcated, partially visualised, or distorted by variation in ultrasound imaging planes and acoustic artefacts. The benchmark quantitative results corroborate this distinction: landmark localisation difficulty varies markedly across measurement tasks, and landmark error does not always translate proportionally to clinical parameter error, as seen from the decoupled MRE and MAE trends in Table~\ref{tab:top10_task_metrics}.

These considerations gain further practical importance under domain‑shift conditions. Coarse‑grained anatomical representations may retain reasonable robustness against unseen acquisition setups, whereas tasks requiring precise sub‑pixel landmark localisation prove far more susceptible to distributional changes in image appearance. This highlights an essential distinction: semantic representation transfer and geometric‑measurement transfer are not equivalent capabilities. A model may successfully recognise anatomical structures and estimate their approximate spatial extent, yet still fail to recover the exact geometric configuration required for trustworthy clinical biometry under new domain conditions. Consequently, accurate derivation of clinical measurements cannot rely purely on visual feature learning alone and necessitates the integration of prior anatomical‑geometric constraints to regularize plausible landmark layouts. Findings from the FoundUS challenge corroborate this viewpoint: top‑ranked performances across individual tasks were consistently achieved by methods that incorporated either training‑embedded geometric regularisation, shape‑based readout modules, or anatomy‑aware inference‑time post‑processing, rather than by vanilla heatmap regression that optimises isolated per‑point losses.

\subsection{Clinical Impact}
Quantitative parameter measurement represents a ubiquitous core component of clinical ultrasound workflows, spanning obstetric prenatal screening, intrapartum labour assessment, and adult cardiac functional evaluation. A broad spectrum of biometric indices guides clinical decision‑making, yet manual ultrasound measurements suffer from well‑documented inter‑observer and intra‑observer variability. Measurement inconsistency originates from differences in operator experience, visual interpretation of anatomical boundaries, caliper‑placement conventions, and real‑time scanning conditions. This variability may lead to divergent clinical conclusions for the same patient, potentially affecting gestational‑age estimation, fetal‑growth surveillance, labour‑progression judgement, and cardiac risk stratification. The clinical burden is further exacerbated in low‑ and middle‑income settings, where shortages of specially trained sonographers and radiologists limit equitable access to high‑quality standardized ultrasound assessment. Against this clinical backdrop, a central motivating objective behind the FoundUS challenge was to investigate whether a single general‑purpose artificial‑intelligence model could reliably perform automated multi‑parameter biometric computation once a standard diagnostic ultrasound plane is acquired.

If realised, such unified automated biometry capabilities would carry far‑reaching translational implications for global ultrasound practice. First, it could mitigate measurement variability by enforcing consistent landmark‑placement and calculation conventions, decoupling final numerical read‑outs to some extent from individual operator subjective judgement. Standardised automatic parameter computation has the potential to improve reproducibility of serial patient follow‑ups, facilitating more trustworthy longitudinal monitoring of fetal growth or progressive cardiac disease. Second, generalist ultrasound biometry models could help bridge capacity gaps in resource‑limited regions: given adequate standard‑plane acquisition by front‑line clinical staff, automated measurement outputs may expand access to quantitative ultrasound evaluation even where expert sonographer manpower is scarce, supporting equitable healthcare delivery across high‑resource and low‑to‑middle‑income populations. Third, unified multi‑task biometry systems can streamline clinical workflows, reducing the repetitive manual caliper‑placing burden on clinicians and freeing human experts to focus on image quality control, clinical interpretation, and patient counselling rather than labour‑intensive point‑by‑point measurement operations.

\subsection{Limitation and Future Prospects}
This study has several important limitations that constrain the interpretation of the FoundUS benchmark results and point toward open research questions for general‑purpose ultrasound biometry foundation‑model development.

First, although the FoundUS dataset aggregates ultrasound data collected from multiple clinical centres and multiple scanner devices, the benchmark evaluation design did not adopt a strict out‑of‑centre generalization setup where data from one centre is entirely reserved for testing while other centres serve as the training pool. Instead, samples originating from different centres were mixed and partitioned across training, validation, and test splits. Such mixed‑centre partitioning enables sufficient sample size for each task and avoids extreme data sparsity for rare landmarks, yet it cannot rigorously quantify genuine cross‑centre out‑of‑distribution generalization performance. Under mixed partitioning, models can still encounter samples with similar centre‑specific imaging characteristics in the training set, which may produce over‑optimistic estimates of real‑world cross‑site transferability. Future benchmark studies should therefore purpose‑build centre‑held‑out evaluation protocols, holding one or more full clinical sites unseen during model development, to systematically investigate how well multi‑task ultrasound biometry models generalize to entirely new clinical environments.

Second, the current challenge evaluation framework focused primarily on landmark localization (MRE) and derived clinical measurement error (MAE) as core ranking metrics. Systematic comparative analysis of model footprint, parameter size, and floating‑point operations (FLOPs) across top‑ranked submissions was absent in the official assessment. High‑performing solutions adopted heterogeneous architectural choices ranging from lightweight adapter‑tuned backbones to large full‑fine‑tuned transformers, multi‑model ensembles, and multi‑view test‑time augmentation stacks. Without standardized reporting of computational cost and model scale, it remains difficult to disentangle whether performance gains originate from improved algorithmic design or simply from increased computational overhead. In clinical deployment scenarios running on point‑of‑care ultrasound hardware, latency and memory consumption impose hard practical constraints. Future challenge evaluation systems should incorporate standardized reporting of model size, FLOPs, inference latency and memory usage as auxiliary evaluation dimensions alongside localization‑measurement accuracy, to support balanced comparison that reflects real‑world deployment requirements.

Third, similar to many existing ultrasound landmark benchmarks, FoundUS relies heavily on static 2‑D image landmark annotations. In routine clinical practice, ultrasound examinations are predominantly acquired as cine‑loop video sequences, where temporal continuity and inter‑frame anatomical constraints carry rich complementary information for robust landmark tracking and biometric computation. Several participating teams (e.g., T2) made preliminary use of temporal priors during pretraining, yet all final inference operated on isolated static frames. Therefore, temporal modelling for continuous video‑based biometry remains largely underexplored in this benchmark. Additionally, the dataset provides only point‑based landmark annotations, without paired dense segmentation masks for most samples. Multiple challenge entries demonstrated that auxiliary segmentation supervision can boost landmark prediction quality; consequently, joint multi‑modal learning that fuses landmark points and segmentation masks represents a promising future research direction.

Fourth, the benchmark evaluates predictions in pixel space using pixel‑based MRE and MAE metrics. Pixel‑level error metrics are convenient for unified comparative ranking across all test samples, but pixel units do not directly correspond to physical millimetre measurements. Variations in imaging depth, field‑of‑view setting, scanner‑specific rendering, and probe configurations alter pixel‑to‑physical‑scale conversion factors across examinations. As a result, identical pixel errors may translate to substantially different real‑world physical measurement deviations, potentially introducing subtle evaluation bias. Where metadata containing spatial calibration information is accessible, future evaluation workflows should complement pixel‑wise metrics with physical‑unit error estimates to better reflect true clinical measurement fidelity.

Fifth, the current benchmark concentrates exclusively on the landmark localization and biometric calculation subtask, presupposing valid, diagnostically adequate standard ultrasound planes as input. It does not address upstream critical steps including standard‑plane detection, plane‑quality assessment, and rejection of non‑diagnostic frames. In real clinical workflows, poor or non‑standard imaging planes are common, and automatic biometric outputs are clinically meaningless without reliable plane screening. Hence, end‑to‑end pipelines integrating plane quality triage, landmark detection and biometric computation deserve further investigation for practical clinical translation.

Finally, all quantitative evaluation was conducted on curated challenge test data. The benchmark lacks prospective multi‑site clinical trial validation under real routine clinical workflow conditions. While the challenge compared algorithm‑generated outputs against expert reference annotations, it did not conduct human‑factor studies that investigate how sonographers of varying seniority interact with model outputs, nor assess the clinical decision impact brought by AI‑assisted biometry. Future work should move beyond offline benchmark testing toward prospective clinical studies, evaluating practical utility, workflow influence, inter‑operator agreement changes and clinical outcome‑relevant metrics before real‑world deployment.

\section{Conclusion}\label{sec:con}
To our knowledge, this work reports the first challenge dedicated to foundation‑model‑driven general‑purpose ultrasound biometry, where diverse solutions built upon natural‑image or ultrasound‑specific pretrained backbones were systematically evaluated across nine heterogeneous measurement tasks covering obstetric and cardiac ultrasound. Our aggregated results show that no single approach dominated all tasks; measurement performance is strongly shaped by the geometric nature of each biometric target, and landmark localization improvements do not automatically translate to accurate clinical parameters, highlighting the necessity of anatomical‑geometric priors that can be implemented via multi‑stage coarse‑to‑fine training or inference‑time post‑processing. While foundation‑model encoders deliver strong visual representations, task‑oriented adaptations including semi‑supervised learning, shape regularisation and anatomy‑aware constraints remain indispensable for reliable multi‑task biometry. This benchmark also reveals outstanding practical barriers including insufficient strict cross‑centre generalization assessment, lack of standardized computational‑cost comparison, and limited support for video‑based inputs and real‑world clinical validation. Collectively, FoundUS underscores that robust generalist ultrasound biometry cannot rely merely on scaling model capacity, and it provides open datasets and evaluation resources to foster further advances toward clinically deployable AI‑driven ultrasound quantitative measurement.

\section*{CRediT authorship contribution statement} Jieyun Bai contributed to Conceptualization, Formal Analysis, Investigation, Methodology, Software, Validation, Visualization, Writing–Original Draft, and Writing–Review \& Editing. Zihao Zhou was involved in Formal Analysis, Investigation, Methodology, Software, Validation, Visualization, and Writing–Review \& Editing. Yitong Tang participated in Formal Analysis, Investigation, Methodology, Software, and Writing–Review \& Editing. Saad Slimani, Victor M. Campello, Isaac Khobo, and Bernard Ohene-Botwe contributed to Conceptualization and Writing–Review \& Editing. Yuxin Huang, Zhenyan Han, Hongying Hou, and Zheng Zheng handled Conceptualization, Validation, and Writing–Review \& Editing. Gongning Luo, Dong Ni, Shuo Li, and Yaosheng Lu were responsible for Conceptualization, Funding Acquisition, and Writing–Review \& Editing. Karim Lekadir managed Funding Acquisition, Project Administration, Resources, Supervision, Writing–Review \& Editing, and Validation. All remaining authors contributed to Methodology, Software, and Writing–Review \& Editing. Specific groups included: Ganjie (Jie Gan, Zhuonan Liang, Lisa B. Mcguire, Jillian L. Clarke, Weidong Cai, Jacqueline Spurway), ViCBiC (Yubo Tan, Shiye Wang, Wenda Shen, Wangwang Yu, Yihao Li, Philippe Zhang, Weili Jiang, Yongjie Li), BioMedIA (Salem Muhsin Ali Binqahal Al Nasi, Arsen Abzhanov, Numan Saeed, Mohammad Yaqub), CQUT-Smart (Zunhui Xia, Hongxing Li, Libin Lan), nkdinsdale95 (Jayroop Ramesh, Valentin Bacher, Mark Eid, Hoda Kalabizadeh, Christian Rupprecht, Ana I. L. Namburete, Pak-Hei Yeung, Madeleine K. Wyburd, Nicola K. Dinsdale), HHL\_hotpot (Zicheng Hu, Nana Liu, Yian Deng, Wei Hu, Cong Tan, Wenfeng Zhang, Mai Tuyet Nhi), Serikbay (Assanali Serikbey, Jiankai Li, Sung-Liang Chen), Baseline (Zihao Zhou, Yaosheng Lu, Yitong Tang, Jieyun Bai), SAM (Marawan Elbatel, Robert Martí, Xiaomeng Li), and nnUnet v2 (Gregor Koehler, Raphael Stock, Klaus Maier-Hein).
\section*{Funding}
This work was supported by Guangzhou Science and Technology Planning Project (2025B03J0127), the National Institute of Hospital Administration (YLXX24AIA006), Sichuan Provincial Cross-Regional Innovation Cooperation Project (2025YFHZ0326), and Key Research and Development Program of Guangxi Province (2023AB22074 and 2024AB04027), 
Natural Science Foundation of Guangdong Province under Grant (2024A1515011886 and 2023A1515012833), High Expert Program (H20240205), Guangzhou Municipal Science and Technology Bureau Guangzhou Key Research and Development Program under Grant 2024B03J1283 and 2024B03J1289, Guangzhou Science and Technology Planning Project under Grant 2023B03J1297, China Scholarship Council under Grant 202206785002, National Key Research and Development Project (2019YFC0120100, 2019YFC0121907, and 2019YFC0121904), National Natural Science Foundation of China under Grant 61901192, and the European Research Council (ERC). The ERC, under the European Union’s Horizon Europe research and innovation programme (AIMIX project - Grant Agreement No. 101044779).(Corresponding author: Jieyun Bai and Yuxin Lasse Hansen.)
\section*{Declaration of Generative AI and AI-assisted technologies in the writing process} 
ChatGPT was utilized to enhance language clarity and readability. The authors reviewed, edited, and assume full responsibility for all content.  
\section*{Declaration of competing interest} The authors have declared no conflict of interest. 
\section*{Acknowledgements}
We thank Guangzhou Lianyin Medical Technology Co., Ltd., which sponsored us, and all individuals involved in data annotation.
\section*{Data availability} Links to the data and code repositories: 

\href{https://github.com/maskoffs/IUGC2024} {\textbf{All challenge-developed algorithms}} (GitHub).

\href{https://www.youtube.com/watch?v=xntGzr70KX8} {\textbf{The Recording of the IUGC session}} (YouTube).
\appendix 
\section{Supplementary Information}
\textbf{Participation Rules.} To guarantee impartiality and transparency in the IUGC Challenge, organizers, data providers, and contributors were barred from taking part in the competition. This restriction stemmed from the fact that data providers and organizers had access to the dataset, including the ground truth of the test set. Nevertheless, individuals affiliated with the organizing institutions were permitted to participate; however, they were ineligible for prizes and would not be included in the leaderboard. Teams that won prizes were required to provide their source codes, present their methodologies at MICCAI 2024, sign all required prize acceptance documents, and submit a detailed paper delineating their methodologies. Additionally, participants undertook to cite both the data challenge paper and this challenge overview paper in their subsequent publications, whether scientific or non-scientific in nature. The outcomes and rankings of the challenge were publicly released upon the completion of the testing phase. Note: Guangzhou Lian-Med Technologies Co., Ltd. is the principal sponsor of the IUGC. Only the organizers and technical groups have access to test case labels.

\textbf{Prize Policies.} The teams that rank first in each task and the top 7 in the comprehensive ranking will receive rewards. The team ranking first in the classification task is T1 (awarded a bonus of 1,000 RMB), the team ranking first in the segmentation task is T2 (awarded a bonus of 1,000 RMB), and the team ranking first in the biological parameter measurement task is T3 (awarded a bonus of 1,000 RMB). The top seven teams in the comprehensive ranking are T1 (awarded a bonus of 3,000 RMB and a certificate), T2 (awarded a bonus of 2,000 RMB and a certificate), T3 (awarded a bonus of 1,000 RMB and a certificate), T4 (certificate), T5 (certificate), T6 (certificate), and T7 (certificate).

\bibliographystyle{model2-names.bst}\biboptions{authoryear}
\bibliography{refs}
\end{document}